\documentclass[11pt,twoside,a4paper,cmspaper,final,collab]{cms-tdr}
\def\svnVersion{0782930-D}\def\svnDate{2026/12/10}\def\cmsCernNoTag{CERN-EP-2026-295}\def\cmsCernDate{\today}\def\cmsMessage{Submitted to the Journal of High Energy Physics}
\begin{document}\cmsNoteHeader{EXO-25-021}

\newlength\cmsTabSkip\setlength{\cmsTabSkip}{1ex}

\providecommand{\cmsTable}[1]{\resizebox{\textwidth}{!}{#1}}

\newcommand{\GKK}{\ensuremath{\mathrm{G}_\mathrm{KK}}\xspace}
\newcommand{\ZPSSM}{\ensuremath{\PZpr_\mathrm{SSM}}\xspace}
\newcommand{\ZPPSI}{\ensuremath{\PZpr_\psi}\xspace}
\newcommand{\mll}{\ensuremath{m_{\Pell\Pell}}\xspace}

\hyphenation{sear-ches}

\cmsNoteHeader{EXO-25-021}

\title{Search for resonant new phenomena in high-mass dilepton final states at \texorpdfstring{$\sqrt{s}=13.6\TeV$}{sqrt(s) = 13.6 TeV} and combination with 13\TeV results}

\date{\today}

\abstract{
A search for heavy resonances decaying into a pair of electrons or muons is presented using proton-proton collision data at a center-of-mass energy of 13.6\TeV, collected by the CMS experiment at the CERN LHC during 2022--2025 and corresponding to an integrated luminosity of 283\fbinv. A model-independent search is performed for narrow resonances with masses between 0.2 and 7\TeV. To maximize the sensitivity, these results are combined with the previous CMS search based on the full $\sqrt{s}=13\TeV$ data set, corresponding to integrated luminosities of 137\fbinv and 140\fbinv in the dielectron and dimuon channels, respectively. No significant deviation from the standard model expectation is observed. Upper limits are set on the ratio of the product of the production cross section and the branching fraction to dileptons of a new resonance to that of the \PZ boson. The combined results provide the most stringent lower mass limits to date on benchmark spin-1 bosons and spin-2 Randall--Sundrum gravitons. In particular, lower mass limits of 5.9 (5.1)\TeV are set at 95\% confidence level on \ZPSSM(\ZPPSI) bosons, corresponding to the sequential standard model (the $\mathrm{E}_6$-motivated $\psi$ model).
}

\hypersetup{
pdfauthor={CMS Collaboration},
pdftitle={Search for resonant new phenomena in high-mass dilepton final states at sqrt(s)=13.6 TeV and combination with 13 TeV results},
pdfsubject={CMS},
pdfkeywords={CMS, BSM}}

\maketitle 

\section{Introduction}

The standard model (SM) is very successful in describing fundamental interactions, yet several experimental observations remain unexplained within its framework, suggesting that it is a low-energy manifestation of a more fundamental theory. This motivates the search for physics beyond the SM (BSM) at high-energy particle colliders. The LHC at CERN, operating at the highest center-of-mass energy currently achievable, provides an ideal environment for probing such phenomena. The present work, conducted using the CMS detector, searches for\TeV-scale BSM resonances in events containing a pair of electrons or muons with high invariant mass. The dilepton channel offers a particularly sensitive probe of BSM physics because of the strong suppression of SM backgrounds in the high-mass region. Additionally, the CMS detector has excellent electron and muon reconstruction capabilities. The distinct signature of high-mass dileptons is predicted by various BSM scenarios that aim to address open questions in particle physics. This search targets the production of new spin-1 and spin-2 resonances.

The presence of additional neutral gauge bosons (\PZpr) is a well-motivated feature of many extensions of the SM. Such states arise naturally in grand unified theories (GUTs), including superstring-inspired constructions and left--right symmetric (LRS) models, where the SM gauge group is embedded into a larger symmetry structure at high energy scales~\cite{Leike:1998wr,Zp_SSM_1}. In particular, $E_6$-based models predict additional $\mathcal{U}(1)$ gauge symmetries, denoted $\mathcal{U}(1)^\prime$, that lead to distinct \PZpr states such as \ZPPSI, while the sequential SM (SSM) introduces a heavy \ZPSSM boson with SM-like couplings, serving as a useful benchmark scenario.

A longstanding open question in particle physics concerns the hierarchy between the electroweak and gravitational scales. This disparity has motivated the development of models with extra spatial dimensions in which gravity propagates in more than three spatial dimensions. In the Randall--Sundrum (RS) model~\cite{Randall:1999ee, Randall:1999vf}, a warped extra dimension generates an exponential hierarchy between the Planck and electroweak scales. A striking prediction of this scenario is the existence of spin-2 Kaluza--Klein (KK) graviton excitations, which could manifest at the LHC as high-mass resonances in the dilepton invariant mass (\mll) spectrum.

Searches for heavy \PZpr gauge bosons in dilepton final states have a long history at the LHC. The CMS and ATLAS searches using the $\sqrt{s}=13\TeV$ data set, corresponding to an integrated luminosity of about 140\fbinv, represent the most sensitive searches prior to this work for dilepton resonances at multi-TeV masses~\cite{CMS:2021_dilepton,ATLAS:2019erb}. The CMS Collaboration set upper limits at 95\% confidence level (\CL) on the ratio of the product of the production cross section and branching fraction to dileptons ($\sigma\mathcal{B}$) for a new resonance relative to that of the SM \PZ boson. The limits are derived for new resonances \PZpr with relative widths $\Gamma_\PZpr/M_\PZpr$ of up to 10\%, where $\Gamma_\PZpr$ is the intrinsic decay width and $M_\PZpr$ is the resonance mass. Lower mass limits of 5.2 (4.6)\TeV were obtained for the \ZPSSM (\ZPPSI) models. Similarly, the ATLAS Collaboration reported no significant deviation from the SM expectation and set limits on the product of the fiducial cross section and the branching fraction to dielectron and dimuon final states for generic resonances with relative widths between 0 and 10\%. In particular, lower mass limits of 5.1 (4.5)\TeV were set on the \ZPSSM (\ZPPSI) bosons at 95\% \CL. The results from the two experiments are in close agreement and provide constraints on a broad class of \PZpr scenarios.

The present search investigates possible deviations from the SM expectation in the dilepton invariant mass spectrum, separately for the dielectron and dimuon channels. The search significantly extends previous CMS results by using $\sqrt{s}=13.6\TeV$ data collected with the CMS detector during the years 2022--2025. This data set corresponds to an integrated luminosity of 283\fbinv, more than twice the size of the 13\TeV data set, and benefits from the increased center-of-mass energy. The higher collision energy enhances the production cross section of high-mass resonances, increasing the sensitivity in the multi-TeV region. In particular, for spin-1 resonances with masses around 6\TeV, the production cross section is increased by approximately 50\% compared with $\sqrt{s}=13\TeV$. The 13.6\TeV results are combined with the previous CMS 13\TeV measurement to maximize the sensitivity to new resonances in the high-mass dilepton final state.

The search is conducted within mass intervals centered on each hypothesized resonance mass. The width of these intervals depends on the assumed intrinsic decay width of the signal and on the mass-dependent detector resolution. The contributions from most SM processes are modeled using simulated samples. The exceptions are backgrounds arising from nonprompt leptons or jets misidentified as leptons, which are instead estimated directly from data using dedicated measurement regions.

A wide range of resonance masses and widths is probed to ensure sensitivity to a variety of signal models. Within each mass window, an unbinned maximum likelihood fit is performed, with the overall background normalization constrained by data. The functional form used to describe the background is derived from a fit to the \mll distribution of the background estimate.

Results are presented in terms of the ratio of the $\sigma\mathcal{B}$ for a new narrow dilepton resonance relative to that of the SM \PZ boson. Expressing the result as a ratio leads to the cancellation or reduction of many correlated experimental and theoretical uncertainties, such that only the residual mass-dependent uncertainties affecting the ratio need to be taken into account.

This paper is organized as follows. A brief description of the CMS detector is provided in Section~\ref{sec:detector}. Signal models that could produce signatures of high-mass dilepton resonances are introduced in Section~\ref{sec:models}, followed by a description of the simulated event samples used in the analysis in Section~\ref{sec:samples}. The event reconstruction and selection criteria are detailed in Section~\ref{sec:objsel}, and the estimation of SM backgrounds is discussed in Section~\ref{sec:backgrounds}. The treatment of systematic uncertainties is presented in Section~\ref{sec:systematics}, followed by the statistical interpretation of the results in Section~\ref{sec:stat}. The final results are reported in Section~\ref{sec:results}, and the paper concludes with a summary in Section~\ref{sec:summary}. Tabulated results can be found in the HEPData record for this analysis~\cite{HEPData}.

\section{The CMS detector}
\label{sec:detector}

The CMS apparatus~\cite{CMS:2008xjf,CMS:2023gfb} is a multipurpose, nearly hermetic detector, designed to trigger on~\cite{CMS:2020cmk,CMS:2016ngn,CMS:2024aqx} and identify electrons, muons, photons, and (charged and neutral) hadrons~\cite{CMS:2015myp,CMS:2018rym,CMS:2014pgm}. Its central feature is a superconducting solenoid of 6\unit{m} internal diameter, providing a magnetic field of 3.8\unit{T}. Within the solenoid volume are a silicon pixel and strip tracker, a lead tungstate crystal electromagnetic calorimeter (ECAL), and a brass and scintillator hadron calorimeter, each composed of a barrel and two endcap sections. Forward calorimeters extend the pseudorapidity ($\eta$) coverage provided by the barrel and endcap detectors. Muons are reconstructed using gas-ionization detectors interleaved with the layers of the steel flux-return yoke outside the solenoid. More detailed descriptions of the CMS detector, together with a definition of the coordinate system used and the relevant kinematic variables, can be found in Refs.~\cite{CMS:2008xjf,CMS:2023gfb}.

Events of interest are selected using a two-tiered trigger system. The first level, composed of custom hardware processors, uses information from the calorimeters and muon detectors to select events at a rate of around 110\unit{kHz} within a fixed latency of 4\mus~\cite{CMS:2020cmk}. The second level, known as the high-level trigger (HLT), consists of a farm of processors running a version of the full event reconstruction software optimized for fast processing, and reduces the event rate to a few kHz before data storage~\cite{CMS:2016ngn,CMS:2024aqx}. 

\section{Signal models}
\label{sec:models}

Many theoretical frameworks predict new phenomena that would appear as high-mass resonances decaying into dilepton final states. In this search, two categories of models are examined: \PZpr bosons arising from additional $\mathcal{U}(1)^\prime$ gauge symmetries, and spin-2 gravitons predicted by the RS model of extra dimensions. In the former category of theoretical models, the extended symmetry (or a combination of symmetries) is spontaneously broken at a certain energy scale, yielding the SM gauge structure as the low-energy limit. If this symmetry breaking occurs at the TeV scale, new gauge bosons \PZpr with masses ($M_{\PZpr}$) accessible at the LHC may arise. The phenomenology of the \PZpr boson depends on how the $\mathcal{U}(1)^\prime$ generators mix, which can be parameterized by a continuous mixing angle within a given model class. Frequently considered scenarios include the generalized sequential model (GSM)~\cite{Accomando:2010fz}, which contains the \ZPSSM boson with SM-like couplings to SM fermions~\cite{Altar:1989}; LRS extensions based on the $S\mathcal{U}(2)_\text{L} \otimes S\mathcal{U}(2)_\text{R} \otimes \mathcal{U}(1)_{\text{B$-$L}}$ gauge group, where B$-$L denotes baryon minus lepton number~\cite{Accomando:2010fz}; and GUTs inspired by the $E_6$ gauge group, which predict the existence of the \ZPPSI boson~\cite{Leike:1998wr,Zp_PSI_3}.

Within the narrow-width approximation~\cite{Accomando:2013sfa}, the dilepton production cross section through a \PZpr boson decay can be written as 
\begin{equation}
\sigma(\text{pp}\to \PZpr\to \ell\ell)
=
c_{\PQu}\,w_{\PQu}(M_{\PZpr})
+
c_{\PQd}\,w_{\PQd}(M_{\PZpr}),
\label{eq:cucd}
\end{equation}
where $c_{\PQu}$ and $c_{\PQd}$ contain the relevant quark couplings and leptonic branching fraction, while $w_{\PQu}$ and $w_{\PQd}$ encode the up- and down-type parton luminosities~\cite{Carena:2004xs,Accomando:2010fz}, respectively. Since these couplings depend on the mixing of the $\mathcal{U}(1)^\prime$ generators, each model traces out a distinct contour in the ($c_\PQd, c_\PQu$) plane as the mixing angle varies. As discussed in Ref.~\cite{Accomando:2010fz}, finite-width effects in the GSM, with width-to-mass ratios reaching up to 12\%, have a negligible impact when translating experimental limits obtained under the narrow-width approximation into the ($c_\PQd, c_\PQu$) parameter space. Likewise, interference between the signal and SM background can be neglected, provided the signal cross section is evaluated within a sufficiently narrow mass window around the \PZpr resonance~\cite{Accomando:2013sfa}. The characteristics of several benchmark models from the three classes described above are summarized in Table~\ref{tab:BenchmarkModels}. 

\begin{table}[htb!]
\centering
\topcaption{
\label{tab:BenchmarkModels}
Benchmarks in the GSM~\cite{Accomando:2010fz}, LRS~\cite{Accomando:2010fz}, and $E_\text{6}$~\cite{Leike:1998wr,Zp_PSI_3} models, with the corresponding mixing angles, the branching fraction of the \PZ boson to dileptons ($\mathcal{B}$), the $c_{\PQu}$, $c_{\PQd}$ parameters and their ratio, and the width-to-mass ratio of the associated \PZpr boson.}
\cmsTable{
\begin{tabular}{lcccccc}
$\mathcal{U}(1)^\prime$ model & Mixing angle  & $\mathcal{B}(\Pe^+\Pe^-)$, $\mathcal{B}(\PGm^+\PGm^-)$   & $c_{\PQu}$               &  $c_{\PQd}$              &  $c_{\PQu}$/$c_{\PQd}$     &  $\Gamma_{\PZpr}$/$M_{\PZpr}$ \\ \hline
GSM                 &               &                      &		               &			         &		                &	 \\
U(1)$_\text{SM}$    &  $-0.072\pi$  &     0.031            & $2.43\times10^{-3}$ & $3.13\times10^{-3}$ &  0.78                & 0.0297 			\\
U(1)$_\text{T3L}$   &    0          &     0.042            & $6.02\times10^{-3}$ & $6.02\times10^{-3}$ &  1.00                & 0.0450 			\\
U(1)$_\text{Q}$     &     0.5$\pi$  &     0.125            & $6.42\times10^{-2}$ & $1.60\times10^{-2}$ &  4.01                & 0.1225 			\\[2ex]
LRS         	        &               &               	     &			           &			         &			            & 			\\
U(1)$_\text{R}$     &     0         &     0.048            & $4.21\times10^{-3}$ & $4.21\times10^{-3}$ &  1.00                & 0.0247 			\\
U(1)$_\text{B$-$L}$   &     0.5$\pi$  &     0.154            & $3.02\times10^{-3}$ & $3.02\times10^{-3}$ &  1.00                & 0.0150 			\\
U(1)$_\text{LR}$    &  $-0.128\pi$  &     0.025            & $1.39\times10^{-3}$ & $2.44\times10^{-3}$ &  0.57                & 0.0207 			\\
U(1)$_\text{Y}$     &    0.25$\pi$  &     0.125            & $1.04\times10^{-2}$ & $3.07\times10^{-3}$ &  3.39                & 0.0235 			\\[2ex]
$E_\text{6}$        &               &                  	 &			&			&						&	\\
U(1)$_{\chi}$       &     0         &     0.061            & $6.46\times10^{-4}$ & $3.23\times10^{-3}$ &  0.20                & 0.0117 			\\
U(1)$_{\psi}$       &     $0.5\pi$  &     0.044	         & $7.90\times10^{-4}$ & $7.90\times10^{-4}$ &  1.00                & 0.0053 			\\
U(1)$_{\eta}$       &   $-0.29\pi$  &     0.037            & $1.05\times10^{-3}$ & $6.59\times10^{-4}$ &  1.59                & 0.0064 		\\
U(1)$_\text{S}$     &   $0.129\pi$  &     0.066            & $1.18\times10^{-4}$ & $3.79\times10^{-3}$ &  0.031                & 0.0117 			\\
U(1)$_\text{N}$     &    $0.42\pi$  &     0.056            & $5.94\times10^{-4}$ & $1.48\times10^{-3}$ &  0.40                & 0.0064 		\\
\end{tabular}
}
\end{table}

The RS model of extra dimensions~\cite{Randall:1999vf, Randall:1999ee} postulates the existence of a single warped additional spatial dimension through which gravity propagates in the full five-dimensional bulk. A key consequence of this framework is the appearance of spin-2 KK excitations of the graviton (\GKK). These states could be produced resonantly at the LHC and detected via their decays into a lepton pair. The phenomenology of these resonances is determined primarily by their masses and the dimensionless coupling parameter $k/\overline{M}_\mathrm{Pl}$, where $k$ denotes the curvature scale (warp factor) of the five-dimensional anti-de Sitter space and $\overline{M}_\mathrm{Pl}$ is the reduced Planck mass. For values of $k/\overline{M}_\mathrm{Pl}$ equal to 0.01, 0.05, and 0.10, the ratio of the intrinsic width of the first KK graviton excitation to its mass is approximately 0.01, 0.36, and 1.42\%, respectively.

\section{Simulated event samples}
\label{sec:samples}

Monte Carlo (MC)-simulated samples are used to describe both background and signal processes, generated for proton-proton ($\Pp\Pp$) collisions at $\sqrt{s}=13.6\TeV$. Dedicated samples are generated for each of the data-taking periods considered in this analysis, reflecting the change in the detector conditions from year to year.

The dominant Drell--Yan (DY) background is simulated using the \POWHEG~v2~\cite{Nason:2004rx,Frixione:2007vw,Alioli:2010xd,Frixione:2007nw,Re:2010bp} event generator at next-to-leading order (NLO) precision. The proton structure is described by the NNPDF3.1 parton distribution functions (PDFs)~\cite{Ball:2017nwa} computed at next-to-next-to-leading order (NNLO). In the sample generation, PDFs are evaluated using the LHAPDF library~\cite{Whalley:2005nh,Bourilkov:2006cj,Buckley:2014ana}. The \PYTHIA~8.306~\cite{Bierlich:2022pfr} generator is used to simulate parton showering, hadronization, and the underlying event, using the CP5 tune~\cite{Sirunyan:2019dfx}. The NLO cross section obtained from \POWHEG is corrected for NNLO effects in perturbative quantum chromodynamics (QCD), and for NLO electroweak effects, using a correction factor that depends on the dilepton invariant mass, obtained using the \FEWZ~3.1 program~\cite{Li:2012wna}. For this calculation, the PDF4LHC21~\cite{Ball_2022} PDF set is used.

Background samples containing single top quark ($\PQt\PW$), top quark pair (\ttbar), and diboson processes ($\PW\PW$, $\PZ\PZ$, $\PW\PZ$) are simulated with \POWHEG~v2, with parton showering and hadronization described by \PYTHIA~8.306, using the same PDF sets as for the DY samples. The \ttbar background is normalized to the NNLO cross section calculated with \textsc{top++}~\cite{Czakon:2011xx} assuming a top quark mass of 172.5\GeV, while the t\PW simulation is normalized to the cross section computed up to NNLO logarithmic precision~\cite{Kidonakis:2010ux}. Contributions from rare SM processes, such as triboson production ($\PW\PW\PW$, $\PW\PW\PZ$, $\PW\PZ\PZ$, $\PZ\PZ\PZ$) and Higgs (\PH) boson production (via vector boson fusion, $\PQt\PQt\PH$, and $\PZ\PH$) are negligible ($<$1\% of the total background) and, therefore, not included in the analysis.

For spin-1 BSM resonances, the signal acceptance and reconstruction efficiency used in the statistical interpretation are derived from DY background samples. This is justified by the similarity of the event kinematics and detector response between spin-1 resonance production and DY production at the same dilepton invariant mass. In particular, the DY process provides a smoothly falling invariant mass spectrum, allowing the signal acceptance and reconstruction efficiency to be evaluated using DY events at the corresponding mass. An example \ZPSSM~boson signal sample with a mass of 6\TeV decaying to electrons or muons is therefore generated only for illustrative purposes using \PYTHIA~8.306. For spin-2 signal interpretations, RS \GKK samples, with the graviton decaying to a pair of electrons or muons, are generated using \PYTHIA~8.306. The simulated graviton mass ranges from 0.2 to 6\TeV.

For all processes, the detector response is simulated using the \GEANTfour~\cite{Agostinelli:2002hh} package. The presence of additional $\Pp\Pp$ interactions in the same or adjacent bunch crossings observed in data (pileup) is incorporated into simulated events by including minimum bias events that have been generated with \PYTHIA. The MC samples are reweighted to reproduce the same pileup distribution as measured in data.

\section{Lepton reconstruction and event selection}
\label{sec:objsel}

\subsection{Electron reconstruction and selection}

Events in the electron channel are required to pass the double-electron path in the HLT, which selects events containing at least two electrons with transverse momentum $\pt > 25\GeV$ and $\abs{\eta} < 2.5$. Electron candidates are reconstructed by combining energy deposits in the ECAL with tracks from the inner tracker. Electrons may lose a significant fraction of their energy through bremsstrahlung in the tracker material, and the emitted photons spread the energy over several ECAL crystals. To account for this effect, neighboring ECAL clusters compatible with the electron trajectory are combined within a fixed geometrical window into superclusters (SCs)~\cite{CMS-ele-paper}. This superclustering procedure is designed to recover the full electron energy by collecting spatially correlated energy deposits in the ECAL. The resulting SCs are then geometrically matched to tracks reconstructed in the inner tracker to define electron candidates. For high-energy electrons, bremsstrahlung can degrade the precision of track parameter measurements, so the candidate energy is taken solely from the ECAL SC, while the electron direction and charge are determined using a combination of tracker and ECAL information.

Electrons are additionally required to pass a set of selection criteria optimized for the identification of high-energy electrons~\cite{CMS-ele-paper}. The lateral spread of energy deposits in the ECAL associated with the electron's SC is required to be consistent with that of a single electron. The electron's track is required to be matched geometrically to the ECAL cluster and to be compatible with originating from the nominal interaction point. Energy deposits in the hadron calorimeter in the direction of the electron, corrected for noise and pileup, are required to be less than 5\% of the electron's energy. Misreconstructed electrons, and electrons in jets, are suppressed by requiring that the electron be isolated in a cone of radius $\Delta R = \sqrt{\smash[b]{(\Delta\eta)^2+(\Delta\phi)^2}} = 0.3$ in both the calorimeter and tracker~\cite{Khachatryan:2016zqb}, where $\phi$ is the azimuthal angle in radians. The isolation is determined from the transverse momenta and energies of particles within the cone, with only well-measured tracks consistent with originating from the same vertex as the electron being considered. 

Electron candidates with $\pt>35\GeV$ are selected in the ECAL barrel region, $\abs{\eta_{\text{SC}}}<1.44$, and the region in the ECAL endcap covered by the tracker, $1.57<\abs{\eta_{\text{SC}}}<2.5$, where $\eta_{\text{SC}}$ is the pseudorapidity of the super-cluster of ECAL deposits making up the electron with respect to the nominal center of the CMS detector. The barrel--endcap transition region $1.44<\abs{\eta_{\text{SC}}}<1.57$ is excluded since it leads to lower quality reconstructed clusters, owing mainly to inactive material consisting of services and cables exiting between the barrel and endcap calorimeters.

No requirement that the dielectron candidates have opposite charges is imposed when forming dielectron candidates, to avoid a loss of efficiency at high mass due to electron charge misidentification. The fraction of same-sign events in DY simulation increases with dilepton invariant mass, rising from around 0.2\% at the \PZ boson peak to approximately 4\% for dielectron masses of a few TeV, due to the increasing probability of charge misidentification for high-energy electrons. 

Events in the electron channel are further categorized according to the detector regions in which the two electrons are reconstructed. Events in which both electrons are reconstructed in the ECAL barrel region are classified as barrel--barrel events, while events containing one electron in the barrel and one in the endcap are classified as barrel--endcap events.

In the endcap region, the background from jets misidentified as electrons is significantly larger. This background primarily originates from $\PW\text{+jets}$ and QCD multijet events. To suppress this background, the selection requires that at least one of the electrons be located in the barrel region. Events where both electrons are found in the endcap are expected to be heavily dominated by jet background and are therefore used as a control region to validate the estimation of this background.

In events that contain more than one electron pair that satisfy the above requirements, the electron pair with the invariant mass closest to the \PZ boson mass (91.188\GeV~\cite{PDG2026}) is selected if this mass is within 20\GeV of the \PZ boson mass. Otherwise, the pair with the highest scalar sum of \pt is selected.

\subsection{Muon reconstruction and selection}

Events in the muon channel are collected with a set of single-muon triggers at the HLT. Only triggers that are not prescaled, \ie, all events passing these triggers are recorded, are considered. The trigger strategy consists of a single-muon trigger that requires the presence of at least one isolated muon with $\pt > 24\GeV$, used to efficiently select events in the region around the $\PZ$ boson peak, and a set of higher-threshold single-muon triggers targeting high-mass events. The main high-threshold trigger requires the presence of at least one muon with $\pt > 50\GeV$, while additional triggers with thresholds of 100 and 200\GeV act as complementary paths that recover a few percent of efficiency. The higher-threshold triggers impose no isolation requirement.

Muon candidates are reconstructed by combining hits in the inner tracking detector with those in the muon system. For muons with $\pt > 200\GeV$, dedicated reconstruction algorithms take into account radiative energy loss in the detector material~\cite{MUO-10-004-PAS,Sirunyan:2019yvv}. Muons are required to have $\pt > 25\GeV$, $\abs{\eta} < 2.4$, and to pass a set of selection criteria optimized for high-\pt muons~\cite{Khachatryan:2014fba}. 

To reject muons produced inside jets, the muons are required to pass a relative track isolation of less than 10\%, \ie, the scalar \pt sum of all tracks found within a cone of $\Delta R < 0.3$ from the muon track should be less than one tenth of the reconstructed muon \pt. This requirement is sufficient for medium-\pt muons. However, in the region of interest of the current search, the muon momentum can reach a few TeV, and the relative isolation alone becomes insufficient. Therefore, an additional requirement on the absolute isolation is applied to all muons. Specifically, the \pt-sum of tracks within $\Delta R < 0.3$ from the muon track is required to be less than 10\GeV. For muons with $\pt \lesssim 100\GeV$, this requirement is redundant, as the relative isolation is more restrictive, while the absolute isolation requirement becomes relevant at higher \pt. This additional requirement has an impact of less than 2\% on the signal acceptance, while significantly reducing background sources originating from nonprompt muons.

Dimuon events are similarly categorized according to the $\eta$ of the reconstructed muons. Events in which both muons satisfy $\abs{\eta}<1.2$ are classified as barrel--barrel events, while events containing at least one muon with $\abs{\eta}>1.2$ are classified as barrel--endcap + endcap--endcap events.

In contrast to the electron case, misreconstruction of the muon charge would indicate a poor resolution of the track fit and thus an unreliable muon \pt measurement. Therefore, to form a dimuon event, two muons of opposite charge are selected. Additionally, to reduce the background from cosmic-ray muons that coincide with a collision event, the three-dimensional angle between the momenta of the two muons should be less than $\pi-0.02$ rad. As in the electron case, for events that contain more than one muon pair that satisfy the above requirements, the muon pair with the invariant mass closest to the $\PZ$ boson mass is selected if this mass is within 20\GeV of the $\PZ$ boson mass. Otherwise, the pair with the highest scalar sum of \pt is selected.

In very rare events (less than 0.1\% of the selected events) that contain both an electron pair and a muon pair satisfying the selection requirements detailed above, both pairs are retained entering the respective channels. The resulting correlation between the channels is negligible.

\section{Background estimation}
\label{sec:backgrounds}

The dominant background source in the signal selection is the DY process. Other SM background processes with smaller contributions include $\ttbar$, $\mathrm{t}\PW$, and diboson (VV) production. Much smaller additional background contributions arise from QCD multijet and $\PW\text{+jets}$ events, collectively referred to as ``jets'' background.

All background processes, except for the jets background, are estimated from simulation. The DY background shape is estimated directly from the \POWHEG samples described in Section~\ref{sec:samples}, with mass-dependent higher-order corrections applied to the cross section. The \ttbar and \ttbar-like (t\PW, VV) processes are validated in a data control region containing an opposite-sign $\Pe\PGm$ pair passing the same lepton requirements as described in Section~\ref{sec:objsel}. The simulation is found to describe both the shape of the mass distribution and the event yield observed in data to within 10\%, a value which is assigned as a normalization uncertainty for these background processes.

Background sources arising from nonprompt leptons or jets misidentified as electrons or muons are estimated using control samples in data. An $\eta$- and \pt-dependent lepton misidentification rate, accounting for differences between the barrel and endcap regions, defined as the probability for a loosely identified lepton to satisfy the tight analysis selection, is measured in data control regions enriched in QCD multijet events. This lepton misidentification rate is then applied to events in which leptons pass a loose selection but fail the tight selection to estimate the contribution of the jets background in the signal region. A conservative uncertainty of 50\% is assigned to the overall normalization of this estimate, based on the validation of the method in a control region enriched in events with misidentified leptons. However, the impact on the final results is negligible, as the contribution of the jets background to the total event yield is only about 1\%.

\section{Systematic uncertainties}\label{sec:systematics}

Various effects can impact the shape or the normalization of the \mll distribution thus leading to systematic uncertainties in the signal and background estimates. To reduce sensitivity to overall normalization uncertainties, the signal prediction is expressed relative to the observed $\PZ \to \Pell\Pell$ yield in data at the \PZ boson peak, corrected for the corresponding acceptance and efficiency. As a result, sources of uncertainty that affect both the high-mass signal and the $\PZ$ boson control region in a correlated way, such as the uncertainty in the integrated luminosity, partially or fully cancel. Therefore, only mass-dependent uncertainties affecting the signal modeling are considered.

One source of uncertainty accounts for residual systematic effects leading to mismodeling in the simulation of the lepton selection efficiency and momentum measurements at high mass, which are not absorbed in the normalization at the \PZ boson peak. These uncertainties are estimated from measurements performed with on-shell $\PZ \to \Pell\Pell$ events with large transverse Lorentz boost, probing lepton \pt up to approximately 1\TeV. The efficiencies measured in data and simulation for the different reconstruction, identification, isolation, and trigger requirements are compared using a tag-and-probe technique~\cite{CMS-ele-paper}, and the observed differences are propagated to the high-mass region. A relative uncertainty of around 4.5 (2.0)\% is considered for the electron (muon) selection efficiency, combining in quadrature the contributions from reconstruction, identification, isolation, and trigger efficiencies.

Additionally, mass scale and resolution uncertainties are considered, which affect the position and width of the signal peak. These uncertainties are estimated from the stability of the reconstructed \PZ boson peak position and width as a function of the lepton \pt, by comparing data and simulation in boosted $\PZ \to \Pell\Pell$ events. In the dielectron channel, uncertainties of 5.0\% and 7.5\% for the mass resolution are considered in the barrel--barrel and barrel--endcap regions, respectively. The mass scale uncertainty is significantly smaller, with values of 0.5 and 1.0\% in the two $\eta$ regions, respectively. For the dimuon channel, an uncertainty of 15\% is considered for the resolution for both $\eta$ regions. For the dimuon mass scale, a constant uncertainty of 0.2\% is considered for masses up to 1\TeV. For higher masses, the uncertainty increases linearly, reaching 1\% for barrel--barrel events and 3\% for events containing at least one endcap muon at 5\TeV. For masses above 5\TeV, the uncertainty is kept constant at these maximum values.

Theoretical uncertainties in the DY cross section at high mass, arising primarily from PDF uncertainties, increase with the dilepton invariant mass and reach around 50\% at $\mll = 7\TeV$. The PDF uncertainties are evaluated using the PDF4LHC21 prescription~\cite{Ball_2022} with the Hessian method. The resulting mass-dependent uncertainties are incorporated into the background parameterization through an analytic function to account for PDF-induced shape variations. Uncertainties arising from the choice of factorization and renormalization scales are negligible compared to the PDF uncertainty at high mass and are therefore not considered.

\section{Statistical interpretation}
\label{sec:stat}

The search is performed using the \mll reconstructed in the ee and $\PGm\PGm$ final states. The presence of a new heavy resonance would manifest as a localized excess over the smoothly falling SM background. 

For each signal mass hypothesis $M_\PZpr$, an extended unbinned likelihood function is constructed from the observed \mll spectrum in data. The fit is performed on the data from all years merged. The likelihoods for the $\eta$ categories are combined to obtain the results. Fit results are presented separately for the dielectron and dimuon channels, and for their combination.

To reduce sensitivity to overall normalization uncertainties, the parameter of interest is defined as the ratio $R_{\sigma}$ of the cross section for dilepton production via a \PZpr boson to the observed cross section for $\PZ \to \Pell\Pell$ in the data control region of $60 < \mll < 120\GeV$:
\begin{equation}
\label{eq:rsigma}
R_\sigma = \frac{\sigma(\Pp\Pp\to \cPZpr+X\to\Pell\Pell+X)}
                {\sigma(\Pp\Pp\to \cPZ+X  \to\Pell\Pell+X)}.
\end{equation}     
This variable has a reduced dependence on the theoretical predictions for the \PZpr boson cross section and on systematic uncertainties that are correlated between high and low \mll, such as selection efficiencies, for which only uncertainties in their stability at high mass remain. The expected signal yield for a given mass hypothesis can be expressed relative to the observed yield at the $\PZ$ boson peak, scaled by the ratio of the product of acceptance and efficiency of the high-mass resonance over the one at the $\PZ$ boson peak. Different parameterizations are used for the product of the mass-dependent acceptance and the efficiency for spin-1 and spin-2 resonances in the two lepton channels and $\eta$ regions.

For each mass hypothesis $M_\PZpr$, the likelihood is constructed in a mass window centered on $M_\PZpr$,
\begin{equation}
    \mll \in \big[\, M_\PZpr - 4\,w(M_\PZpr), \; M_\PZpr + 4\,w(M_\PZpr) \,\big],
\end{equation}
where $w(M_\PZpr)$ is defined as the linear sum of the resonance intrinsic width and the experimental mass resolution. If the initial window contains fewer than 100 data events, the mass range is increased symmetrically until the window contains at least 100 events. This sets an upper limit of around 10\% on the statistical uncertainty in the local background estimate within the mass window. The window is chosen to balance statistical precision in the background determination with robustness against potential mismodeling from distant regions of the spectrum. 

The signal is modeled with the convolution of a Breit--Wigner distribution, to describe the intrinsic decay width of the resonance, and a double-sided Crystal Ball function~\cite{Oreglia:1980cs,Gaiser:1982ix} with mass-dependent parameters, to model the detector response. The selection efficiency, mass scale, and resolution are implemented as nuisance parameters with log-normal priors. The parameters are treated as uncorrelated among the different channels.

The background contribution in the likelihood is described by a smooth analytic function. This parameterization is derived from the total expected background spectrum, which is constructed by summing all individual background contributions. These include simulated processes (DY, $\ttbar$, tW, and diboson production), as well as the estimate of the jets background, as described in Section~\ref{sec:backgrounds}. The individual background components are varied according to their associated systematic uncertainties before being combined into the total background distribution; the following analytic function is then fitted to this total distribution over the invariant mass range $180 < \mll < 7000\GeV$:
\begin{equation}
f(\mll) = \exp\left(p_{0} + p_{1} \mll + p_{2} \mll^{2}\right) \mll^{p_{3}},
\label{eq:bkg_param}
\end{equation}
where $p_{0}$--$p_{3}$ are free parameters determined from the fit. To account for variations in the background shape across the full mass range, the parameters are determined independently in three overlapping intervals: [180, 650], [550, 3400], and [1500, 7000]\GeV. The resulting parameterizations are used for signal mass hypotheses in the corresponding ranges [200, 580], (580, 2000], and (2000, 7000]\GeV, respectively. The overlap between the intervals ensures that the likelihood window for each signal mass hypothesis, considering a relative intrinsic width of 0.6\%, remains contained within the corresponding parameterized region, avoiding discontinuities near the transition boundaries. Separate parameterizations are obtained for the different $\eta$ regions.

The robustness of the background parameterization is validated through dedicated signal-injection and bias studies. In the signal-injection studies, pseudo-data samples with injected signal contributions are fitted and the extracted signal strengths are found to be consistent with the injected values within uncertainties. Additional bias studies are performed by generating pseudo-data using an alternative background parameterization and fitting them with the nominal background function used in the analysis. No significant bias in the extracted signal strength is observed.

In the likelihood fit, the resulting background shape is normalized to the data yield in the mass window around the examined mass hypothesis. The function parameters are fixed to the values obtained from the fit to the background estimates.  The background rate is constrained with a log-normal prior distribution, which is chosen to be wide enough not to significantly constrain the likelihood, so that the statistical uncertainty of the background estimate dominates the result. Therefore, a log-normal distribution with a width of 40\% is used. The PDF uncertainty is parameterized with a mass-dependent fourth-order polynomial function, which can multiplicatively change the shape of the background. The multiplication factor is implemented as a nuisance parameter. The PDF uncertainties are around 1\% at $\mll = 200\GeV$, and increase up to approximately 50\% at $\mll = 7\TeV$.

The statistical interpretation is performed at 95\% \CL using Bayesian techniques known to have good frequentist coverage properties~\cite{PDG2026}. A uniform prior restricted to non-negative values is used for the signal cross section, and the nuisance parameters are marginalized in the construction of the posterior distribution. The 95\% upper limit is defined as the value below which 95\% of the posterior probability is contained. The results are obtained using the Markov chain MC method of the CMS statistical analysis tool \textsc{Combine}~\cite{CMS:2024onh}, which is based on the \textsc{RooFit}~\cite{Verkerke:2003ir} and \textsc{RooStats}~\cite{Moneta:2010pm} frameworks.

\subsection{Combination with \texorpdfstring{$\sqrt{s}=13\TeV$}{sqrt(s) = 13 TeV} results}\label{subsec:combination}

The 13.6\TeV results obtained with data collected in the years 2022--2025 are combined with the 13\TeV ones from Ref.~\cite{CMS:2021_dilepton}. The 13 and 13.6\TeV systematic uncertainties are treated as uncorrelated in the combination. The parameter of interest, $R_{\sigma}$, defined in Eq.~\eqref{eq:rsigma}, is specified for a given center-of-mass energy. While the combination of significances is straightforward, deriving limits from data sets collected at different center-of-mass energies requires additional treatment. In particular, the limits must be expressed in terms of a common definition of $R_{\sigma}$. Since the sensitivity of the combined result is dominated by the 13.6\TeV data set, the combined limits are expressed in terms of the $R_{\sigma}$ value corresponding to $\sqrt{s}=13.6\TeV$.

The measurement~\cite{CMS:2021_dilepton} constrains $R_{\sigma}$ at $\sqrt{s}=13\TeV$. To combine this result with the present search, the 13\TeV signal ratio is rescaled to the equivalent value at $\sqrt{s}=13.6\TeV$. This correction accounts for the different evolution of the signal cross section between the two center-of-mass energies and is given by
\begin{equation}
R_{\sigma}^{13\TeV}(M_\PZpr) =
R_{\sigma}^{13.6\TeV}(M_\PZpr)
\frac{r_\PZ}{r_{\PZpr}(M_\PZpr)},
\label{eq:Run2scale}
\end{equation}
where
\begin{equation}
r_Z = \frac{\sigma_Z^{13.6\TeV}}{\sigma_Z^{13\TeV}},
\qquad
r_{Z'}(M_\PZpr) = \frac{\sigma_{Z'}^{13.6\TeV}(M_\PZpr)}
{\sigma_{Z'}^{13\TeV}(M_\PZpr)}.
\end{equation}
Here, $r_Z$ denotes the ratio of the inclusive \PZ boson cross sections at 13.6 and 13\TeV, while $r_{Z'}(M_\PZpr)$ denotes the ratio of the \PZpr boson production cross sections for a resonance of mass $M_\PZpr$ at the two center-of-mass energies. The PDF evolution with center-of-mass energy depends on the dilepton mass, resulting in a mass-dependent correction factor for the \PZpr boson production cross section. The correction factor is derived using the SSM signal and is also applied to the spin-2 signal as an approximation.

\section{Results}\label{sec:results}

\begin{figure}[!htb]
\centering
\includegraphics[width=0.49\textwidth]{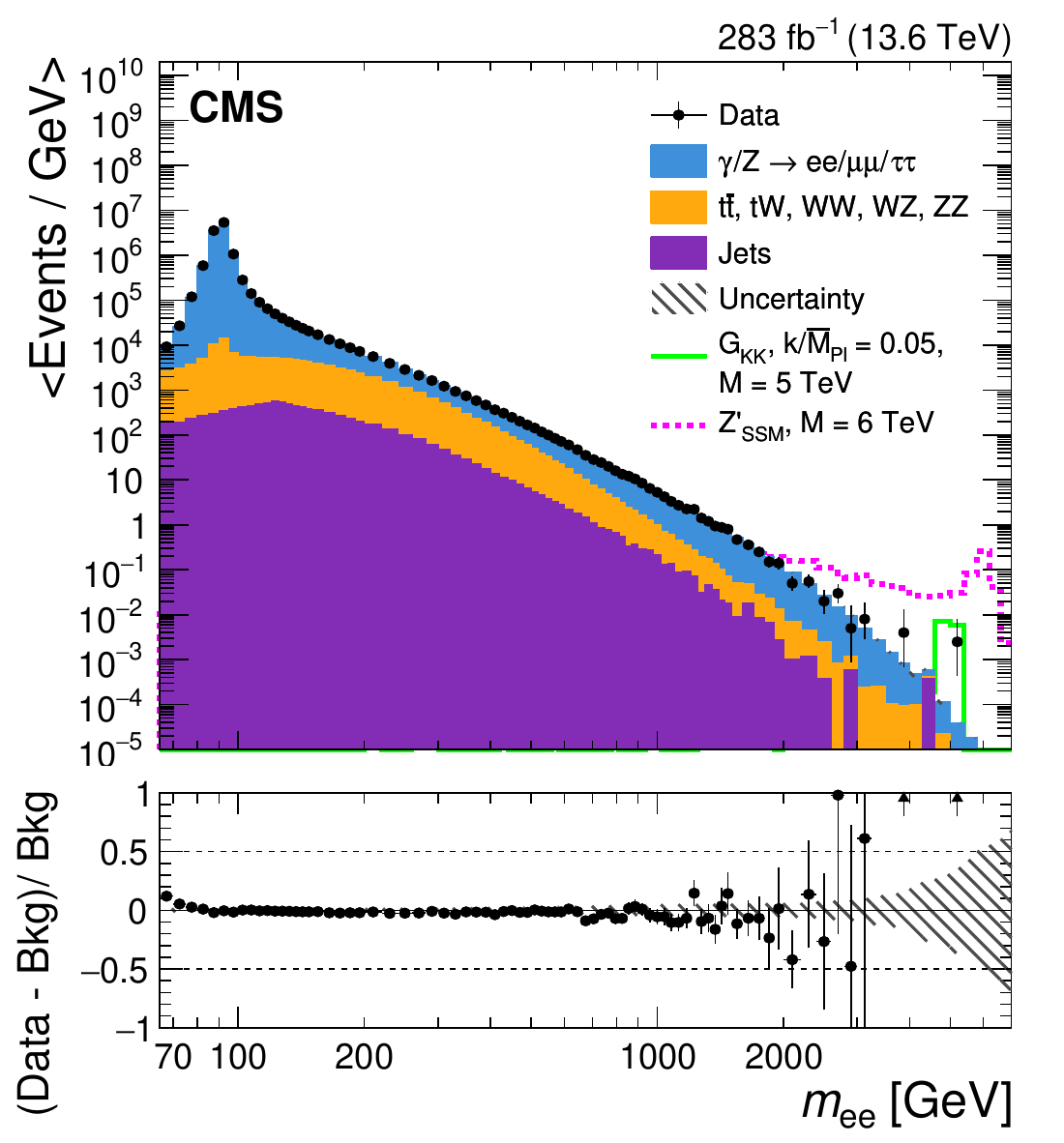}
\includegraphics[width=0.49\textwidth]{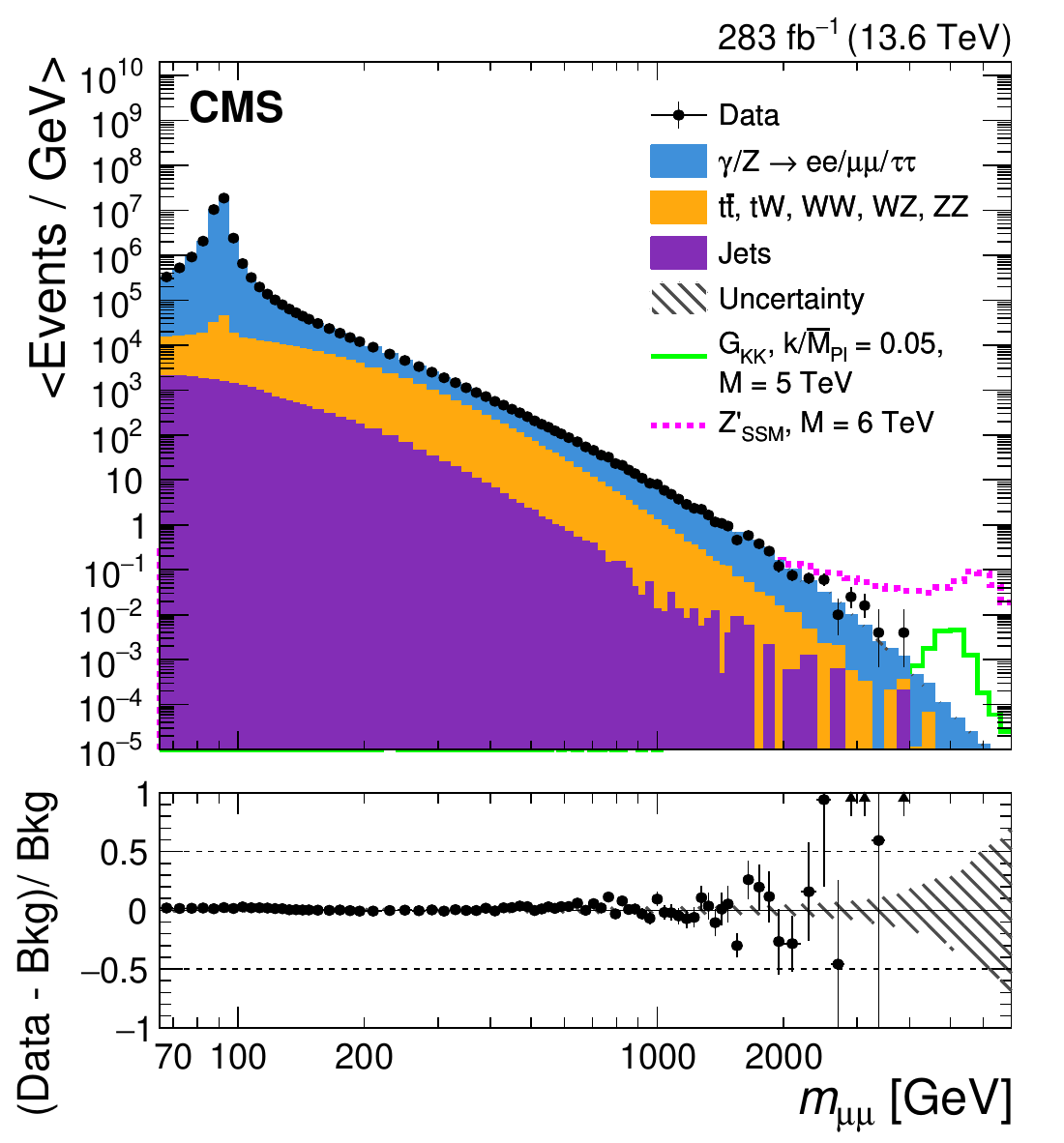}
\caption{The dielectron (left) and dimuon (right) invariant mass distributions, combining the two $\eta$ categories in each lepton channel. Two example signal distributions, corresponding to a \ZPSSM boson with a mass of 6\TeV and a \GKK graviton with a mass of 5\TeV and coupling parameter $k/\overline{M}_\mathrm{Pl}=0.05$, are also shown for illustration. The arrows in the ratio panels indicate data points that lie outside the displayed range. For bins with zero observed events, the upper statistical uncertainty is not shown. The bin width varies from 5\,GeV at low mass to 400\,GeV at high mass. The shaded bands in the ratio panels represent the combined statistical and systematic uncertainty in the background prediction.}
\label{fig:dileptonmass_run3}
\end{figure}

Figure~\ref{fig:dileptonmass_run3} presents the invariant mass distribution of the dielectron (left) and dimuon (right) pairs combining the 2022--2025 data sets. The plots combine the two $\eta$ categories of each lepton channel. Two example signal distributions, for a \ZPSSM boson with a mass of 6\TeV and a \GKK graviton with a mass of 5\TeV and a coupling parameter of $k/\overline{M}_\mathrm{Pl} = 0.05$, are also depicted for illustration. The data agree well with the background prediction in both dielectron and dimuon mass distributions. The highest mass event is observed for the dielectron channel in the barrel--barrel $\eta$ category and corresponds to an invariant mass of 5216\GeV. In total, ten events are observed with a mass above 3\TeV, four in the dielectron and six in the dimuon channel. The measured masses are 3010, 3212, 3884, and 5216\GeV in the dielectron channel and 3075, 3100, 3109, 3114, 3485, and 3969\GeV in the dimuon channel.

\begin{figure}[!htb]
\centering
\includegraphics[width=0.49\textwidth]{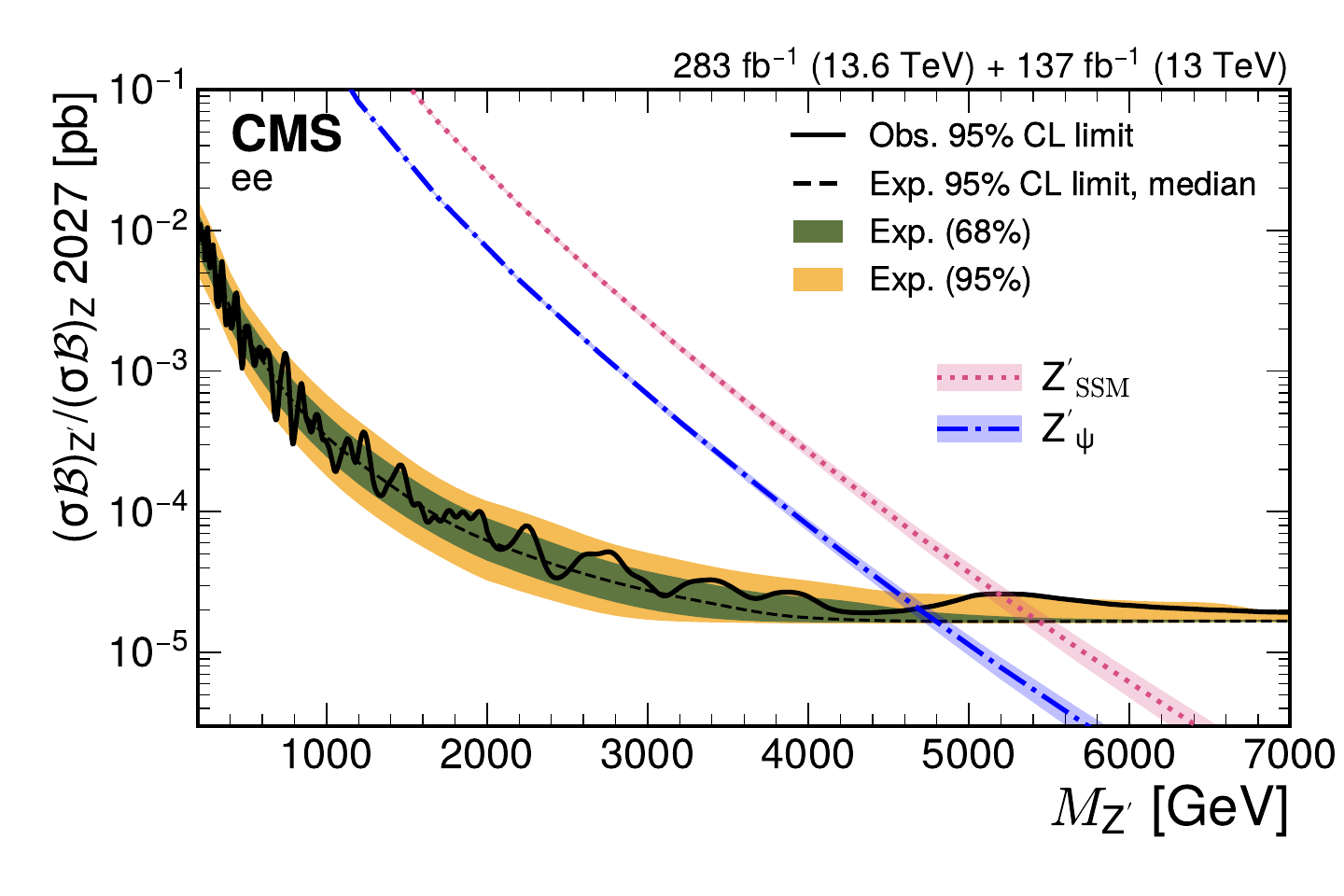}
\includegraphics[width=0.49\textwidth]{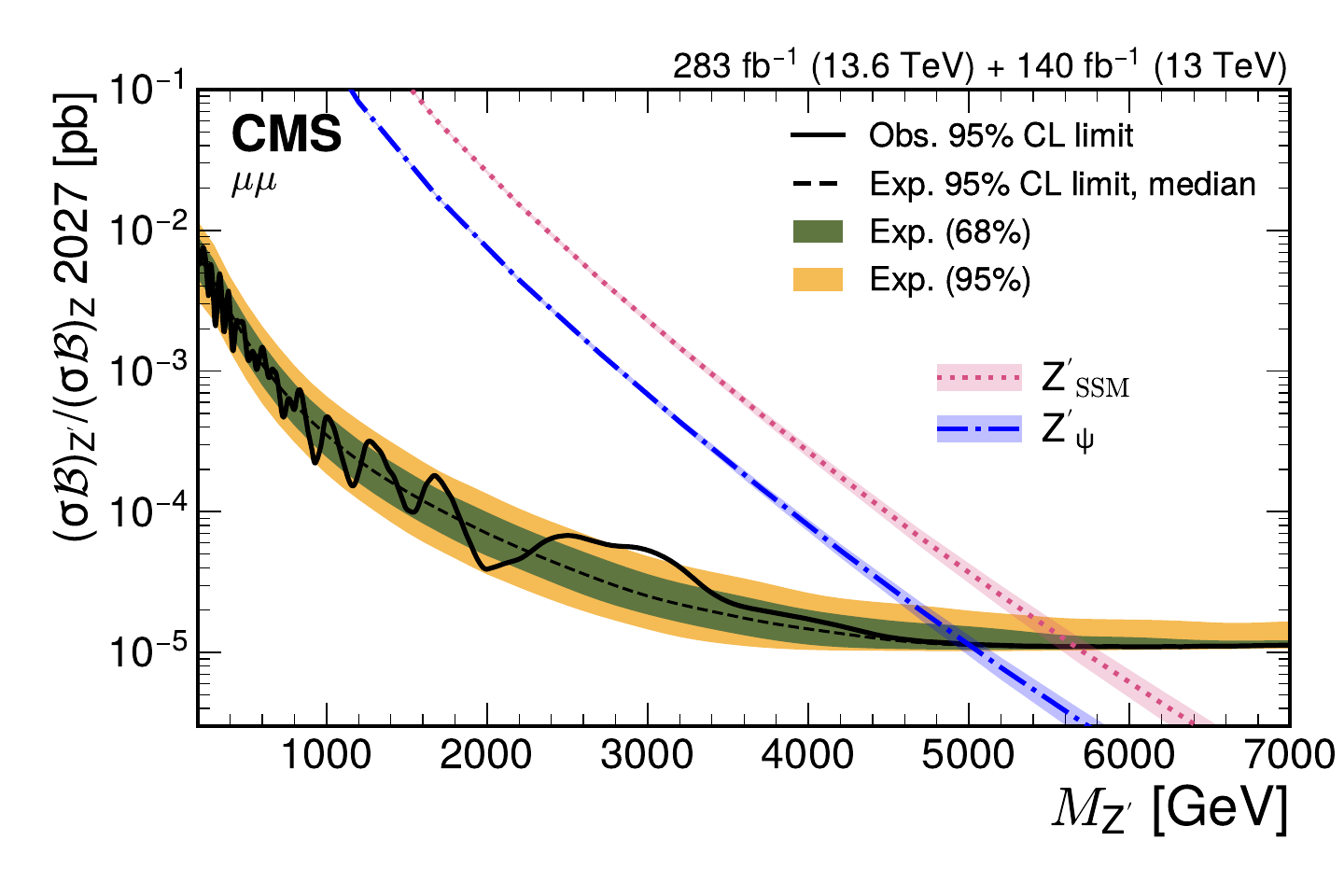}
\includegraphics[width=0.49\textwidth]{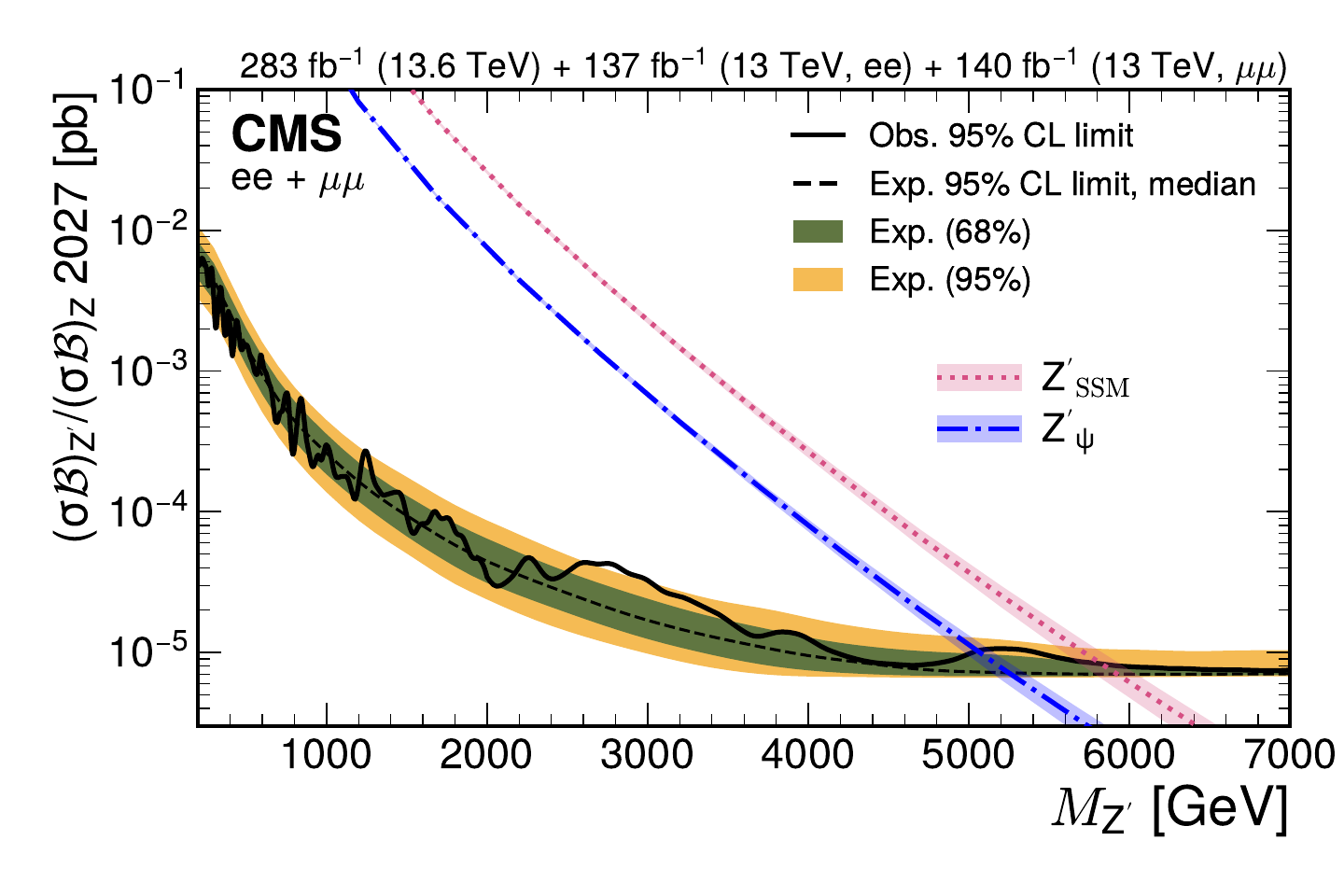}
\caption{The upper limits at 95\% \CL on the $\sigma\mathcal{B}$ for a spin-1 resonance with a width equal to 0.6\% of the resonance mass relative to the $\sigma\mathcal{B}$ of a \PZ boson, multiplied by the \PZ boson production cross section of 2027 pb~\cite{2026_Zxsec}, for the dielectron channel (upper left), the dimuon channel (upper right), and their combination (lower). The shaded bands correspond to the 68\% and 95\% quantiles for the expected limits. Theoretical predictions for \ZPSSM and \ZPPSI cross sections with the PDF uncertainty band are shown for comparison.}
\label{fig:limits_spin1}
\end{figure}

Following the statistical analysis described in Section~\ref{sec:stat}, upper limits are set at 95\% \CL on the ratio of the $\sigma\mathcal{B}$ in the dilepton channel of a new resonance to that of the SM \PZ boson. The resulting limits, derived from the combination of the 2022--2025 data-taking periods with the previously published 13\TeV results~\cite{CMS:2021_dilepton}, are shown for a narrow spin-1 resonance with a relative intrinsic width of 0.6\% in Fig.~\ref{fig:limits_spin1}. The upper left plot corresponds to the dielectron channel and the upper right to the dimuon channel, while the lower plot presents the limits for the combined lepton channels. To express the results directly in terms of the production cross section of the new resonance, the limits shown in Fig.~\ref{fig:limits_spin1} are multiplied by the SM \PZ boson production cross section at $\sqrt{s}=13.6\TeV$ of 2027 pb~\cite{2026_Zxsec}. Theoretical predictions for the cross sections of \ZPSSM and \ZPPSI resonances are also depicted. The cross section curves are calculated at NLO using \MGvATNLO~\cite{Alwall_2014} and the NLO NNPDF4.0 set~\cite{Ball_2022_NNPDF4}. The PDF uncertainties are shown as a narrow band around the cross section curve.

Table~\ref{tab:limits_spin1} summarizes the observed and expected lower mass limits in the \ZPSSM and \ZPPSI models. For comparison, limits of the ATLAS and CMS 13\TeV analyses are shown, together with limits obtained using the 13.6\TeV data set of the present search before being combined with the 13\TeV data set. For the combination of the dielectron and dimuon channels, the observed lower limits are 5.9\TeV for the \ZPSSM and 5.1\TeV for the \ZPPSI. These limits are significantly improved compared to the corresponding 5.2 and 4.6\TeV mass limits reported by the 13\TeV CMS analysis~\cite{CMS:2021_dilepton}. The improvement is primarily driven by the substantially larger data set used in this analysis. In addition, the increase in the LHC center-of-mass energy from 13 to 13.6\TeV significantly enhances the production cross section for very massive resonances. 

\begin{table}[htbp]
\centering
\setlength{\tabcolsep}{4.0pt}
\topcaption{The observed (Obs.) and expected (Exp.) 95\% \CL lower limits in TeV on the masses of spin-1 \ZPSSM and \ZPPSI bosons.}\label{tab:limits_spin1}
\begin{tabular}{lccccc}
\multirow{2}{*}{Channel} & \multirow{2}{*}{Model} & \multicolumn{4}{c}{Obs. (Exp.) lower limits at 95\% \CL [\TeVns{}]} \\
& & 13\TeV ATLAS~\cite{ATLAS:2019erb}& 13\TeV CMS~\cite{CMS:2021_dilepton}& 13.6\TeV CMS & 13 + 13.6\TeV CMS\\
\hline
ee & $\ZPSSM$ & 4.9 (4.9) & 4.7 (4.7) & 5.1 (5.3) & 5.2 (5.5) \\
ee & $\ZPPSI$ & 4.1 (4.3) & 4.1 (4.1) & 4.6 (4.6) & 4.7 (4.8) \\
$\PGm\PGm$ & $\ZPSSM$ & 4.5 (4.5) & 4.9 (4.9) & 5.5 (5.5) & 5.7 (5.7) \\
$\PGm\PGm$ & $\ZPPSI$ & 4.0 (4.0) & 4.3 (4.3) & 4.8 (4.8) & 5.1 (5.1) \\
ee$+\PGm\PGm$ & $\ZPSSM$ & 5.1 (5.1) & 5.2 (5.1) & 5.6 (5.8) & 5.9 (6.0) \\
ee$+\PGm\PGm$ & $\ZPPSI$ & 4.5 (4.5) & 4.6 (4.6) & 5.0 (5.1) & 5.1 (5.3) \\
\end{tabular}
\end{table}

As shown in Table~\ref{tab:limits_spin1}, the observed limits in the dielectron channel are less stringent than the expected limits. As illustrated in Fig.~\ref{fig:dileptonmass_run3}, a high-energy dielectron event with an invariant mass of 5.2\TeV is observed. This corresponds to a very rare event in a region where the expected SM background is extremely small: above 5.2\TeV in the dielectron channel, only 0.016 background events are expected, while one event is observed. In this high-mass region, the mass windows used in the fit are wide, such that this event falls within the mass windows of all signal hypotheses with masses around 5\TeV and above. Consequently, in this nearly background-free region, the single observed event weakens the observed exclusion limits for these hypotheses. The resulting observed limits remain within the 95\% uncertainty band of the expected limits.

\begin{figure}[!htb]
\centering
\includegraphics[width=0.49\textwidth]{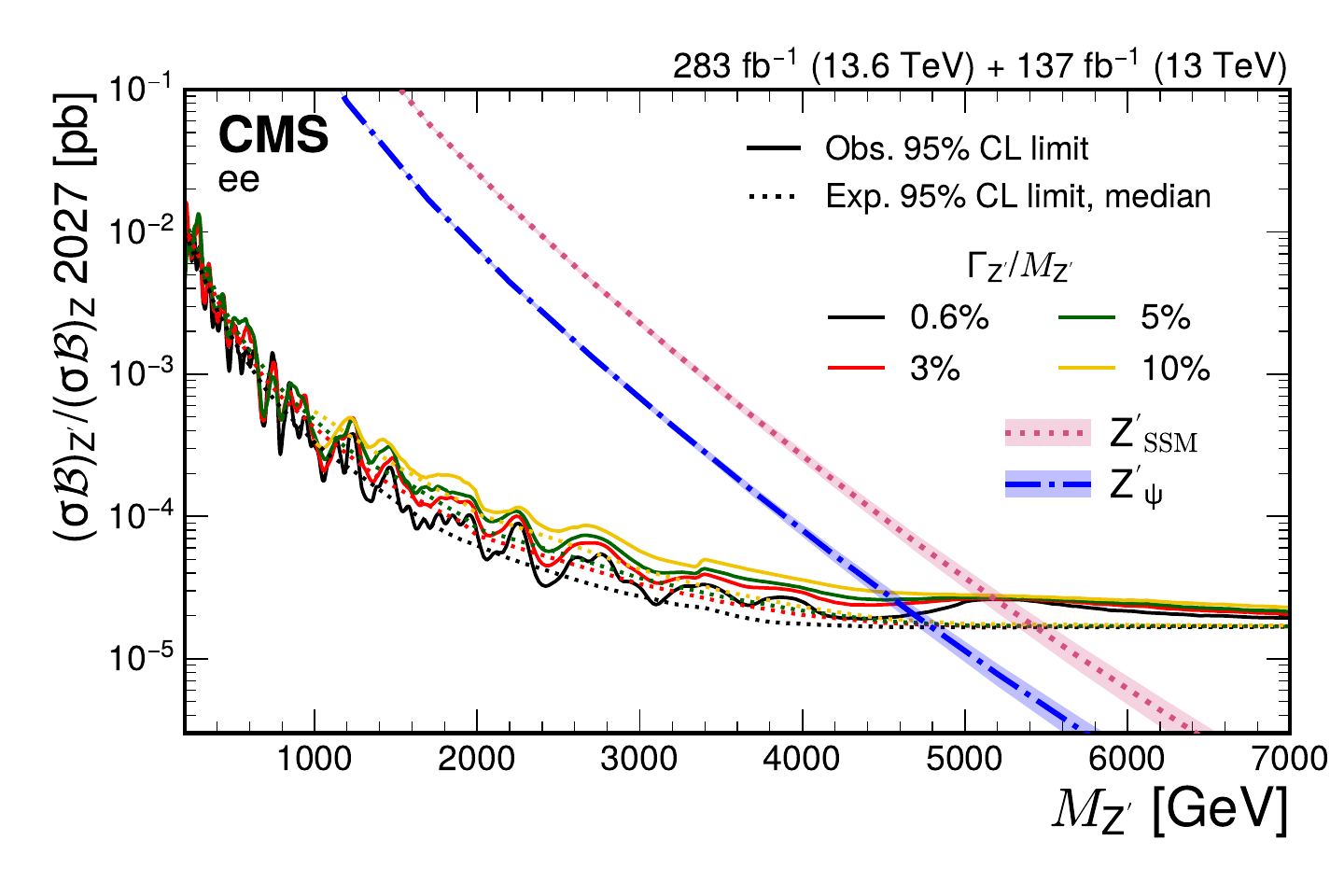}
\includegraphics[width=0.49\textwidth]{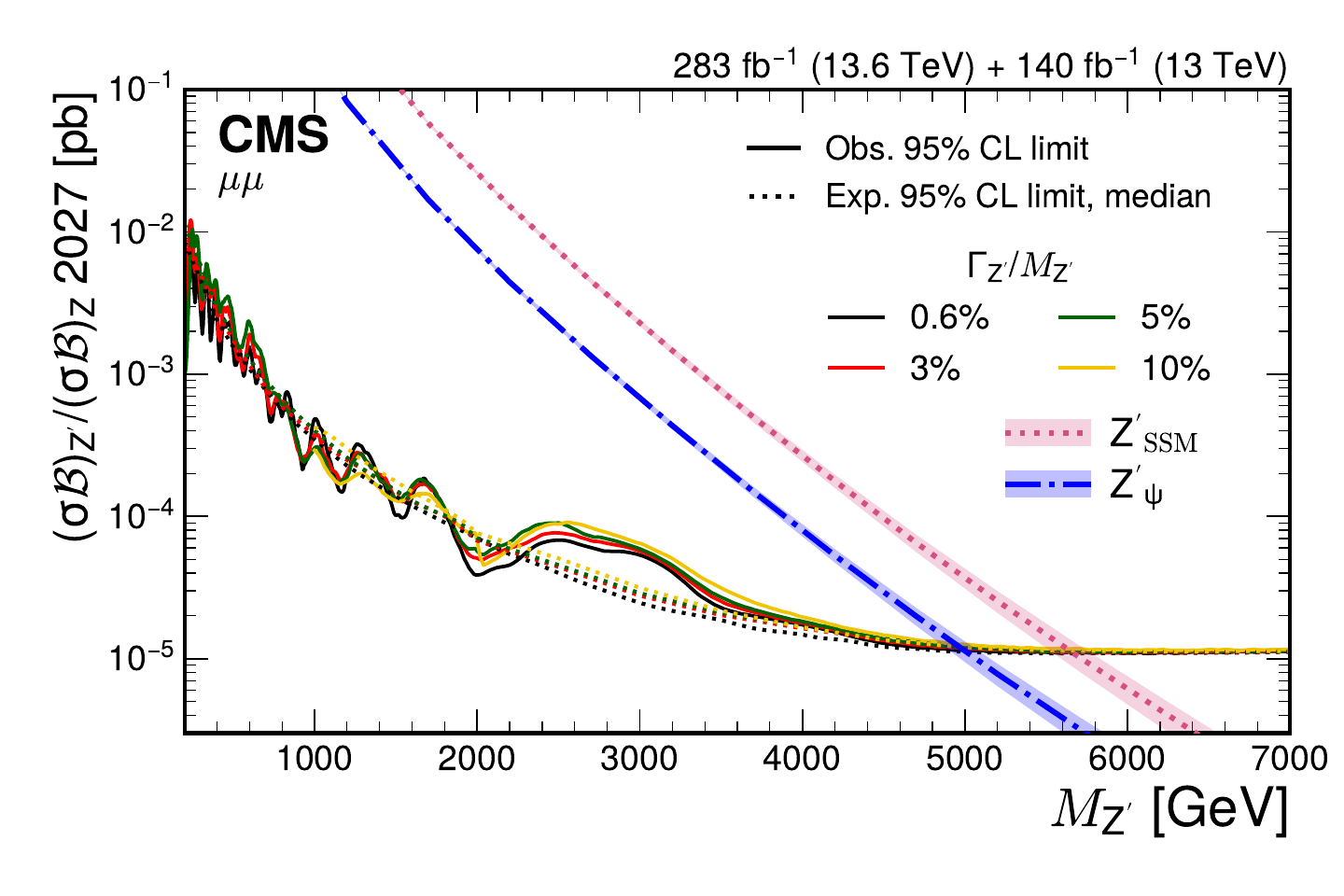}
\includegraphics[width=0.49\textwidth]{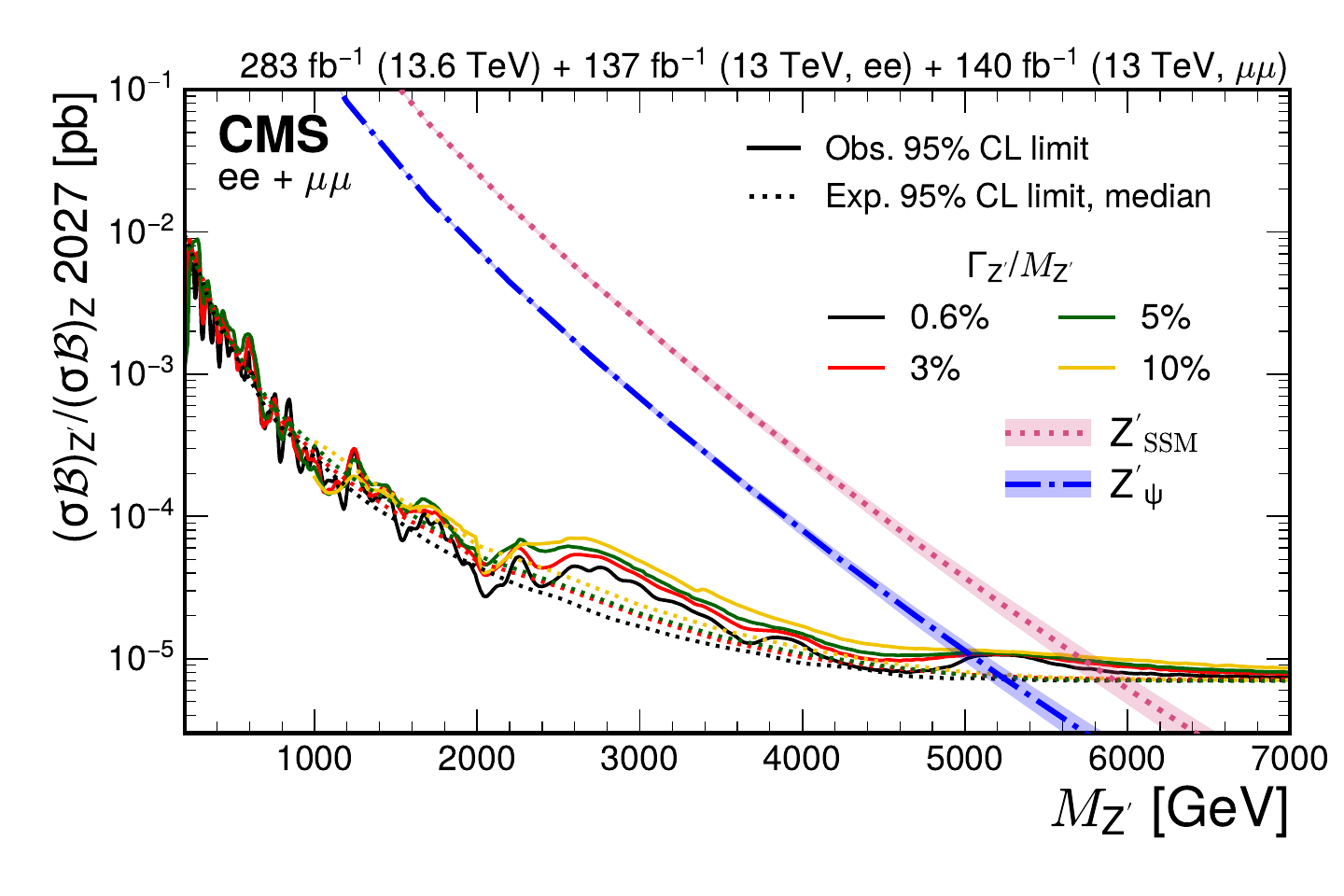}
\caption{The upper limits at 95\% \CL on the $\sigma\mathcal{B}$ for a spin-1 resonance, for widths equal to 0.6, 3.0, 5.0, and 10.0\% of the resonance mass relative to the $\sigma\mathcal{B}$ of a \PZ boson, multiplied by the \PZ boson production cross section of 2027 pb~\cite{2026_Zxsec}, for the dielectron channel (upper left), the dimuon channel (upper right), and their combination (lower). Theoretical predictions for \ZPSSM and \ZPPSI cross sections with the PDF uncertainty band are shown for illustrative purposes.}
\label{fig:limits_spin1_widths}
\end{figure}

Limits are additionally computed for several hypotheses for the resonance width. Figure~\ref{fig:limits_spin1_widths} illustrates the expected and observed limits for 0.6, 3.0, 5.0, and 10.0\% widths. Lower thresholds on the resonance mass are chosen to avoid biasing the limits due to the choice of background shape for the wider resonances. The thresholds are 200\GeV for the 0.6, 3.0, and 5.0\% widths, and 1000\GeV for the 10.0\% width. The limit curves for the different widths converge for high resonance masses, where the background expectation approaches zero. For lower masses, the limits become weaker with increasing width as wider resonances are not as easily distinguished from the background.

To quantify any discrepancies between the observed data and the expected background, the $p$-value~\cite{Gross:2010qma} for the background-only hypothesis is calculated as a function of the resonance mass hypothesis, following the methodology described in Ref.~\cite{CMS-NOTE-2011-005}. The same mass windows as for the limit calculation are used and the resulting $p$-values depend on the assumed resonance width. Similar to the exclusion limits computed for different width hypotheses, lower mass thresholds are determined based on the potential bias in the fitted number of signal events introduced by the choice of the background parameterization. As this extraction of signal yields is found to be more susceptible to these biases, the resulting thresholds are higher than for the limit setting. The threshold is 200\GeV for a width of 0.6\%, and 1000\GeV for widths of 3.0, 5.0, and 10.0\%.

\begin{figure}[!htb]
\centering
\includegraphics[width=0.49\textwidth]{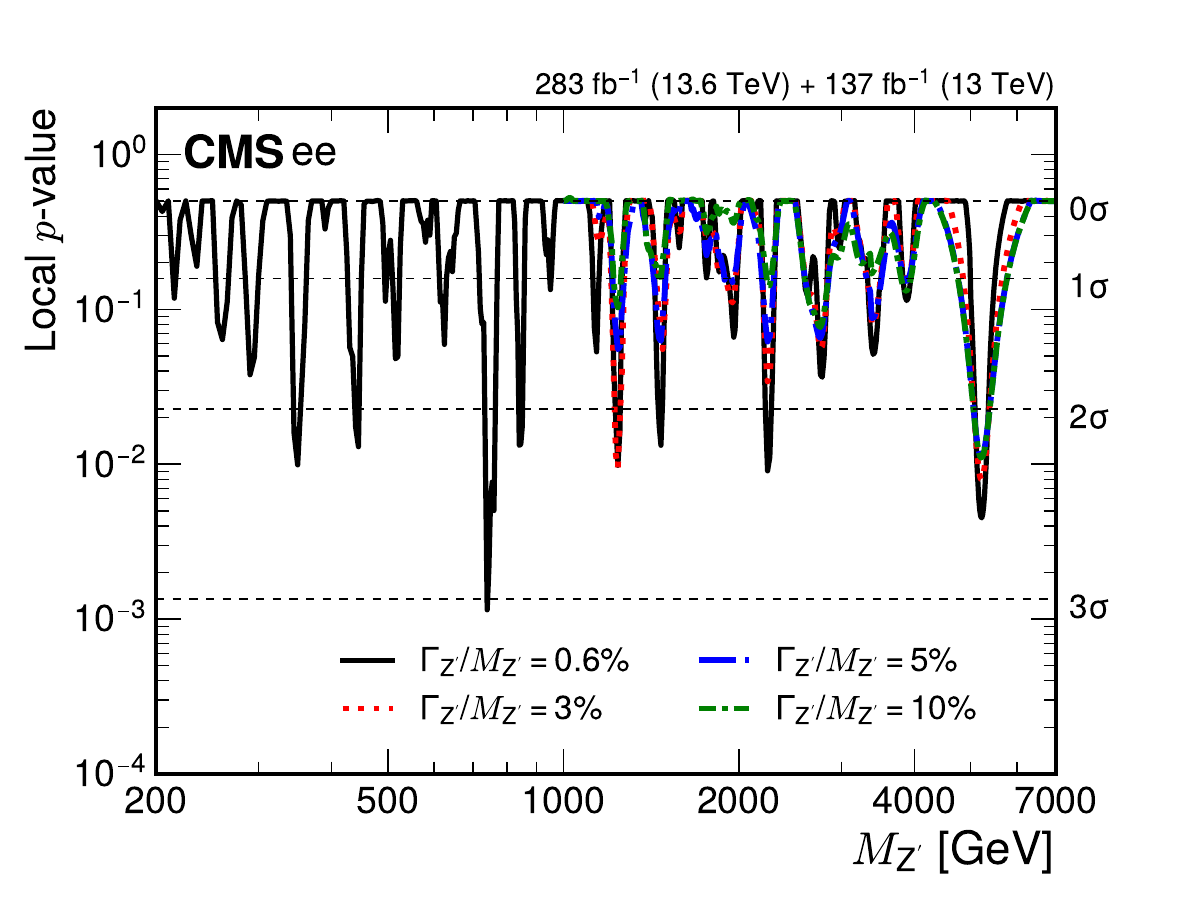}
\includegraphics[width=0.49\textwidth]{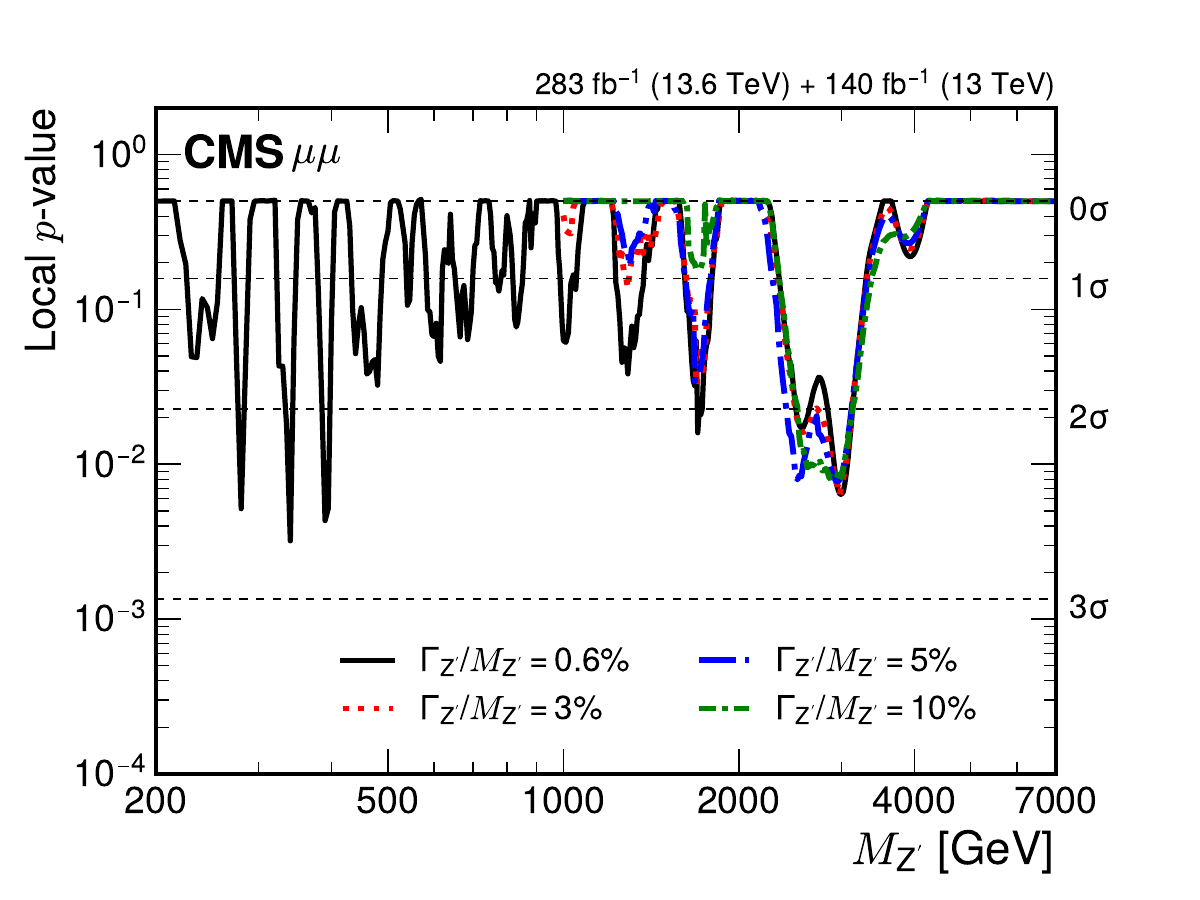}
\includegraphics[width=0.49\textwidth]{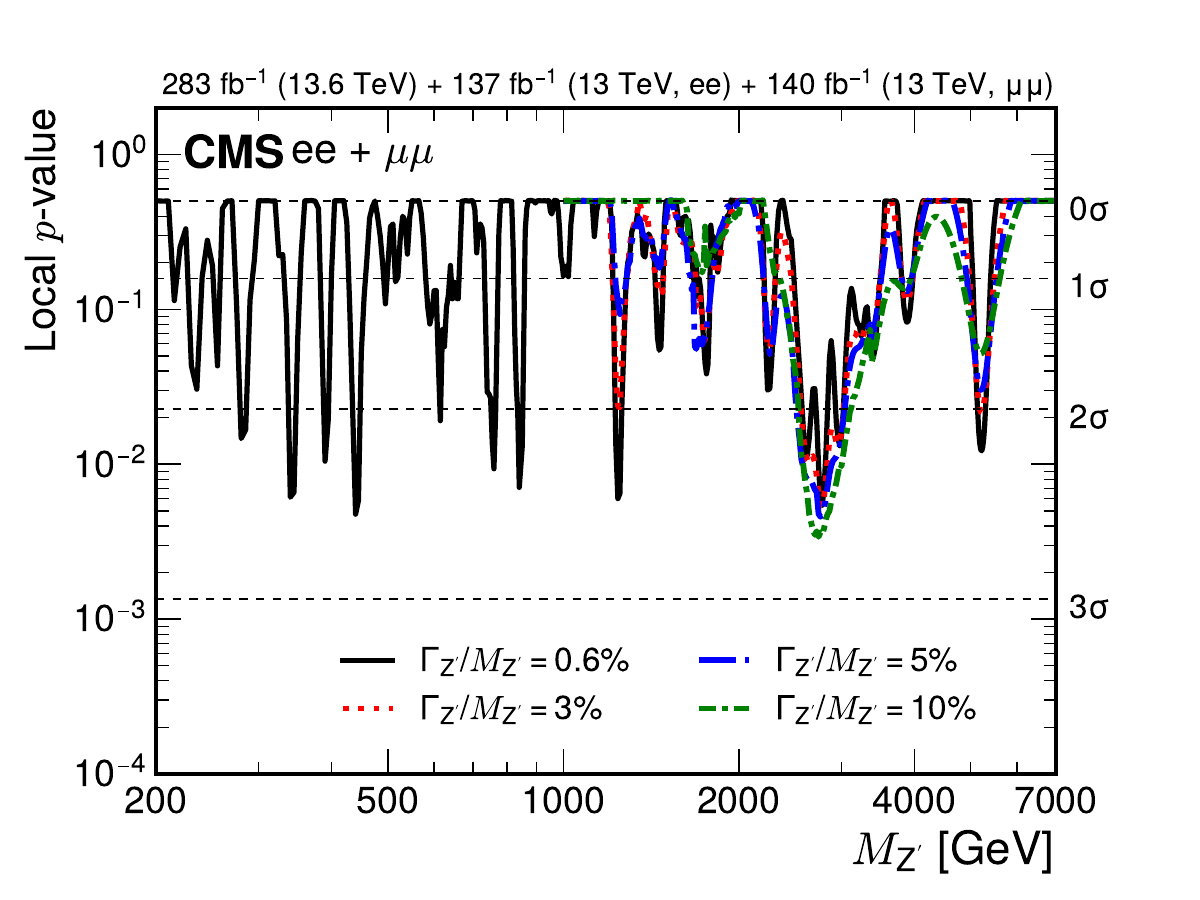}
\caption{The observed local $p$-value for a given resonance mass hypothesis for the dielectron channel (upper left), the dimuon channel (upper right), and their combination (lower), as a function of the resonance mass. The four lines correspond to different signal width hypotheses.}
\label{fig:pvalues_spin1}
\end{figure}

The corresponding $p$-values are presented in Fig.~\ref{fig:pvalues_spin1}. In the narrowest width case and for the combination of the two lepton channels, the most significant deviations are observed at 440, 2780, and 1240\GeV, corresponding to a local significance of 2.60, 2.54, and 2.50 standard deviations (S.D.). The isolated dielectron event at 5.2\TeV yields a local significance of 2.24 S.D. For the dielectron channel alone, a local significance of 3 S.D. is observed at 740\GeV, driven by the 13\TeV data set. A test with a broad (25\%) resonance signal was performed to quantify the slight excess of events around 3\TeV, and yielded a local significance below 3 S.D.

\begin{figure}[!htb]
\centering
\includegraphics[width=0.49\textwidth]{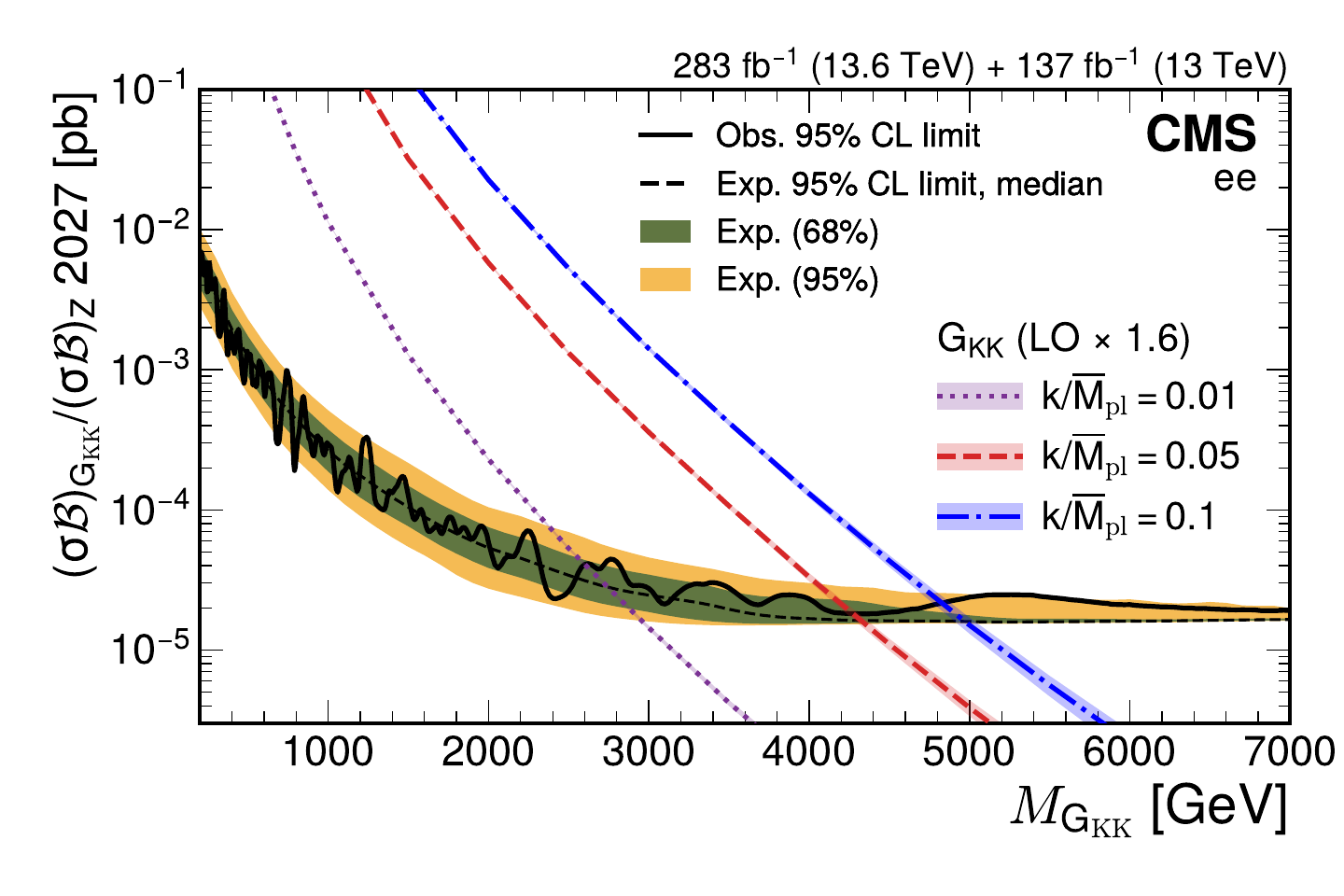}
\includegraphics[width=0.49\textwidth]{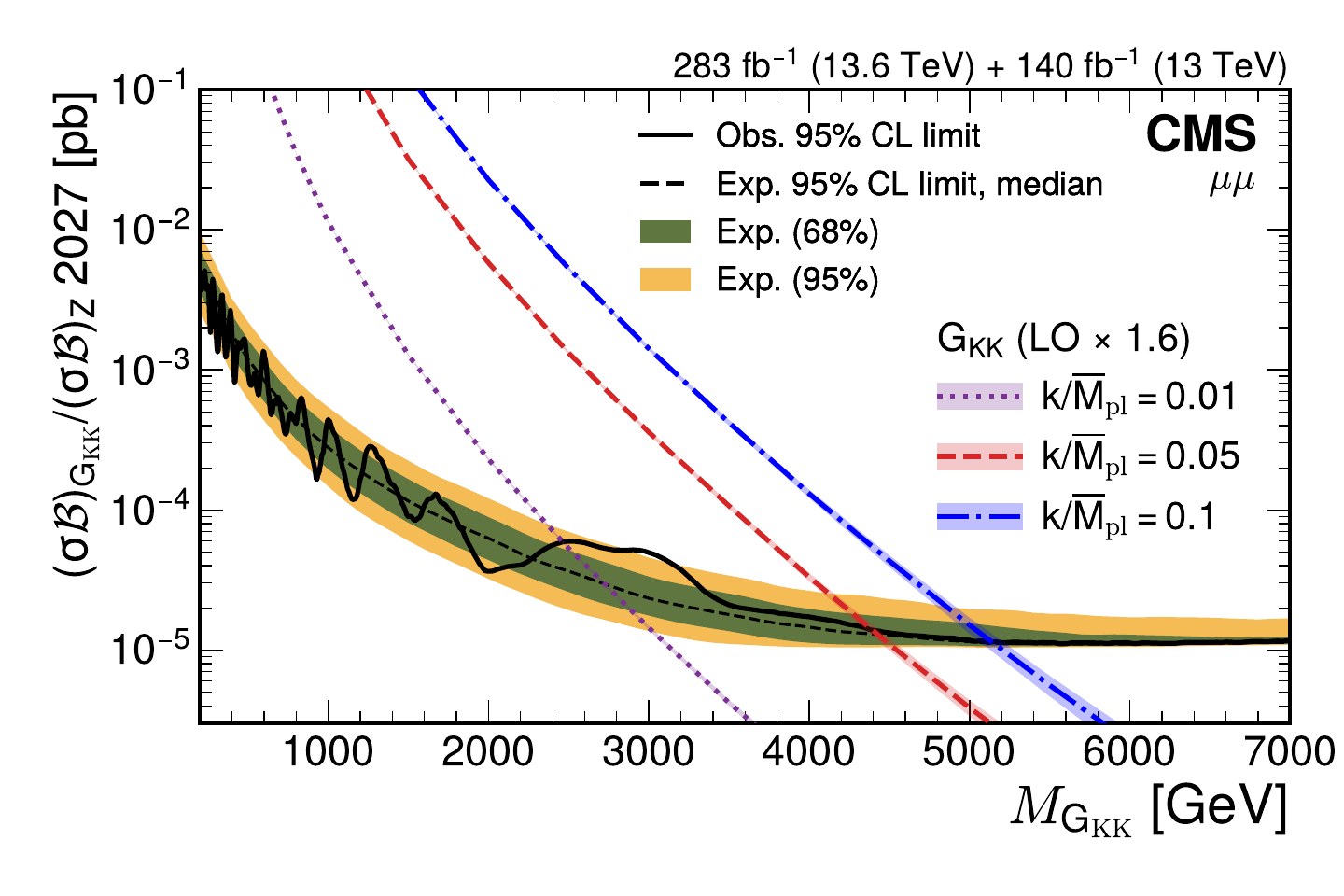}
\includegraphics[width=0.49\textwidth]{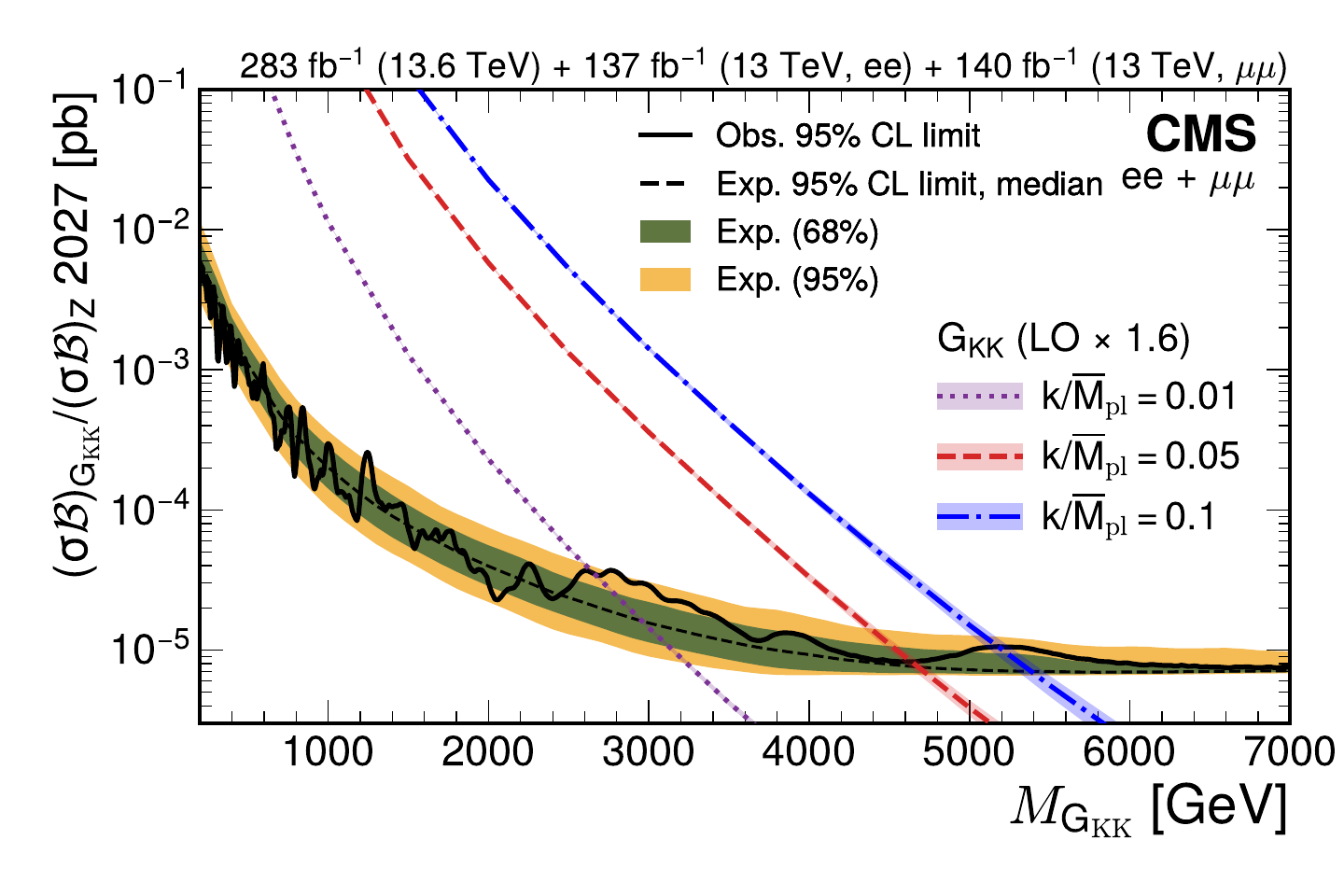}
\caption{The upper limits at 95\% \CL on the $\sigma\mathcal{B}$ for a spin-2 resonance \GKK with a width equal to 0.6\% of the resonance mass relative to the $\sigma\mathcal{B}$ of a \PZ boson, multiplied by the \PZ boson production cross section of 2027\unit{pb}~\cite{2026_Zxsec}, for the dielectron channel (upper left), the dimuon channel (upper right), and their combination (lower). The shaded bands correspond to the 68\% and 95\% quantiles for the expected limits. Theoretical predictions for the cross section of a \GKK graviton with a width equal to 0.01, 0.36, and 1.42\% corresponding to coupling parameters $k/\overline{M}_\mathrm{Pl}$ of 0.01, 0.05, and 0.10, respectively, are depicted. The band around the curves corresponds to the PDF uncertainties.}
\label{fig:limitsRS}
\end{figure}

In addition to the spin-1 resonances, limits are also calculated for spin-2 resonances, as shown in Fig.~\ref{fig:limitsRS}, derived from the combination of the 2022--2025 data-taking periods with the previously published 13\TeV results~\cite{CMS:2021_dilepton}. For the limit derivation, the main difference compared to the spin-1 case is the product of the signal acceptance and efficiency as a function of the resonance mass. The calculation is performed assuming a narrow resonance with a relative intrinsic width of 0.6\%. Theoretical predictions for the cross section of a \GKK graviton with a coupling parameter of $k/\overline{M}_\mathrm{Pl}$ equal to 0.01, 0.05, and 0.10 are also shown. The cross section curves are calculated at leading order (LO) using \PYTHIA8~\cite{Bierlich:2022pfr} and the NLO NNPDF4.0 set~\cite{Ball_2022_NNPDF4}. To approximate the cross section at NLO precision, a constant $k$-factor of 1.6 is applied to the LO predictions, following the prescription adopted in the 13\TeV CMS analysis~\cite{PrakashMathews_2005}. The PDF uncertainties are shown as a narrow band around the cross section curves. Although the intrinsic graviton width of the depicted models reaches 1.42\% for $k/\overline{M}_\mathrm{Pl}=0.1$, the cross-section limits obtained under the assumption of an intrinsic width of 0.6\% remain consistent at the relevant excluded masses.

Table~\ref{tab:limits_spin2} summarizes the expected and observed mass limits in the \GKK graviton model with coupling parameters of $k/\overline{M}_\mathrm{Pl}$ of 0.01, 0.05, and 0.10. The limits are improved compared to the 13\TeV results, where the observed lower mass limits for a \GKK graviton with coupling parameters $k/\overline{M}_\mathrm{Pl}$ of 0.01, 0.05, and 0.10 were 2.5, 4.2, and 4.8\TeV, respectively. 

\begin{table}[htbp]
\centering
\topcaption{Observed (Obs.) and expected (Exp.) 95\% \CL lower limits in TeV on the masses of a spin-2 \GKK graviton with coupling parameters of $k/\overline{M}_\mathrm{Pl}$ of 0.01, 0.05, and 0.10.}\label{tab:limits_spin2}
\begin{tabular}{lccc}
\multirow{2}{*}{Channel} & \multicolumn{3}{c}{Obs. (Exp.) lower limits at 95\% \CL [TeV]} \\
& $k/\overline{M}_\mathrm{Pl}\rule{0pt}{2.5ex} = 0.01$ & $k/\overline{M}_\mathrm{Pl} = 0.05$ & $k/\overline{M}_\mathrm{Pl} = 0.1$ \\
\hline
ee & 2.7 (2.8) & 4.3 (4.4) & 4.9 (5.0) \\
$\PGm\PGm$  & 2.5 (2.8) & 4.4 (4.5) & 5.2 (5.2) \\
ee$ + \PGm\PGm$ & 2.7 (3.0) & 4.7 (4.7) & 5.2 (5.4) \\
\end{tabular}
\end{table}

\begin{figure}[htb]
\centering
\includegraphics[width=0.65\textwidth]{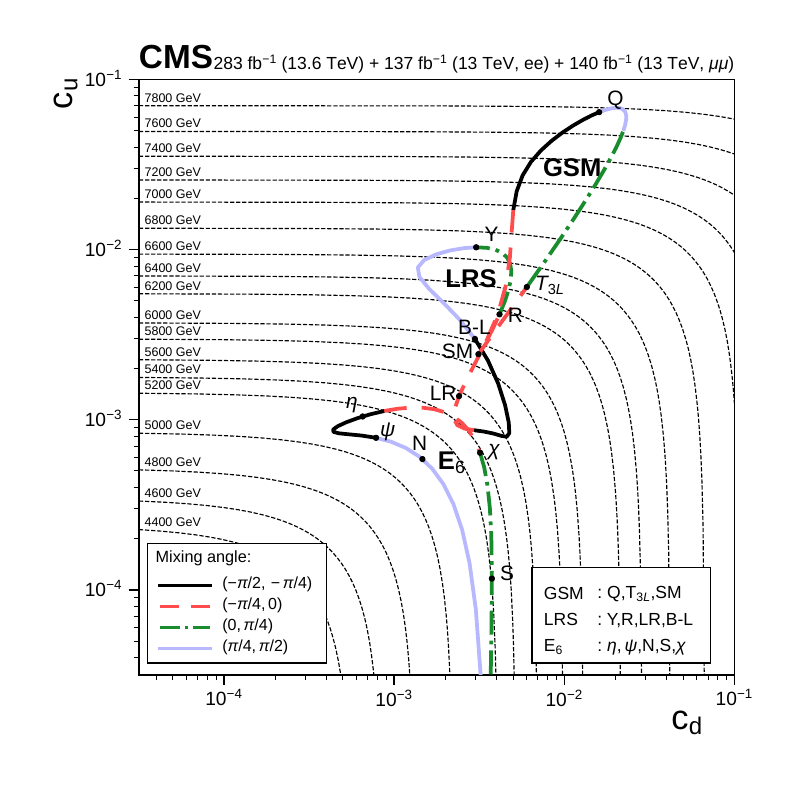}
\caption{
Observed lower limits on the \PZpr boson mass in the $(c_{\PQd},c_{\PQu})$ plane, obtained from the combined 95\% \CL upper limits in the dielectron and dimuon channels corresponding to the 0.6\% width hypothesis. Each dashed black contour corresponds to a fixed excluded \PZpr boson mass. The thick colored curves show the trajectories of the GSM, LRS, and $E_6$ models as their mixing angles are varied. The line styles indicate different mixing-angle intervals, as defined in the lower-left legend, while the lower-right legend lists the benchmarks.
}
\label{fig:CuCd}
\end{figure}

To provide a complementary and less model-dependent interpretation, the observed limits corresponding to the narrowest width hypothesis of 0.6\% are recast in the generalized coupling plane $(c_{\PQd},c_{\PQu})$, as shown in Fig.~\ref{fig:CuCd} for the combination of the dielectron and dimuon channels. The recasting is based on the expression for the dilepton production cross section in the narrow-width approximation given in Eq.~(\ref{eq:cucd}). For each assumed $M_{\PZpr}$, the observed upper limit therefore defines a contour in the $(c_{\PQd},c_{\PQu})$ plane, shown by the dashed black contours. The contours are extrapolated beyond 7\TeV, where the mass dependence of the observed cross-section limits becomes sufficiently small that the limits are approximately flat. The thick colored curves show the trajectories of the GSM, LRS, and $E_6$ model classes as the corresponding mixing angle is varied. Their intersections with the black contours give the lower mass limits for each model realization. The excluded masses exceed 5\TeV for all benchmark trajectories and reach 7.8\TeV in the GSM class. Although the GSM benchmark with the highest exclusion has a width of approximately 12\%, the use of the narrowest-width limits is justified by the negligible impact of finite-width effects, as discussed in Section~\ref{sec:models}.

\section{Summary}\label{sec:summary}
A search for resonant new phenomena in the dilepton invariant mass spectrum has been performed using proton-proton collision data collected at $\sqrt{s}=13.6\TeV$, corresponding to an integrated luminosity of 283\fbinv. Events containing high-mass dielectron and dimuon pairs were reconstructed and selected using algorithms optimized for leptons with high transverse momentum. The observed invariant mass distributions are found to be consistent with the predictions of the standard model, and no significant excess is observed. The results are combined with the previous CMS search based on $\sqrt{s}=13\TeV$ data~\cite{CMS:2021_dilepton} to improve the sensitivity to high-mass dilepton resonances.

Upper limits at 95\% confidence level are set on the ratio of the product of the production cross section and the branching fraction to dileptons for a new narrow resonance relative to that of the standard model \PZ boson. The combined results are interpreted in benchmark models predicting spin-1 resonances, including the sequential standard model and superstring-inspired scenarios. Lower mass limits of 5.9 (5.1)\TeV are obtained for the \ZPSSM\ (\ZPPSI) models.

The combined results are also interpreted in the context of spin-2 graviton excitations in the Randall--Sundrum model of warped extra dimensions. For coupling parameters $k/\overline{M}_{\mathrm{Pl}}$ of 0.01, 0.05, and 0.10, graviton masses below  2.7, 4.7, and 5.2\TeV are excluded, respectively. The limits obtained for both spin-1 and spin-2 resonances represent the most stringent constraints to date in the dilepton final state.

A complementary interpretation is provided in the generalized coupling plane $(c_{\PQd},c_{\PQu})$. Masses below 5\TeV are excluded for all considered models, with the exclusion reaching 7.8\TeV for the generalized sequential model.

\begin{acknowledgments}
We congratulate our colleagues in the CERN accelerator departments for the excellent performance of the LHC and thank the technical and administrative staffs at CERN and at other CMS institutes for their contributions to the success of the CMS effort. In addition, we gratefully acknowledge the computing centers and personnel of the Worldwide LHC Computing Grid and other centers for delivering so effectively the computing infrastructure essential to our analyses. Finally, we acknowledge the enduring support for the construction and operation of the LHC, the CMS detector, and the supporting computing infrastructure provided by the following funding agencies: SC (Armenia), BMFWF and FWF (Austria); FNRS and FWO (Belgium); CNPq, CAPES, FAPERJ, FAPERGS, and FAPESP (Brazil); MES and BNSF (Bulgaria); CERN; CAS, MoST, and NSFC (China); MINCIENCIAS (Colombia); MSES and CSF (Croatia); RIF (Cyprus); SENESCYT (Ecuador); ERC PRG and PSG, TARISTU24-TK10 and MoER TK202 (Estonia); Academy of Finland, MEC, and HIP (Finland); CEA and CNRS/IN2P3 (France); SRNSF (Georgia); BMFTR, DFG, and HGF (Germany); GSRI (Greece); MATE and NKFIH (Hungary); DAE and DST (India); IPM (Iran); SFI (Ireland); INFN (Italy); MSIT and NRF (Republic of Korea); MES (Latvia); LMTLT (Lithuania); MOE and UM (Malaysia); BUAP, CINVESTAV, CONACYT, LNS, SEP, and UASLP-FAI (Mexico); MOS (Montenegro); MBIE (New Zealand); PAEC (Pakistan); MSHE, NSC, and NAWA (Poland); FCT (Portugal);  MESTD (Serbia); MICIU/AEI, PCTI, Comunidad de Madrid, and Xunta de Galicia (Spain); MOSTR (Sri Lanka); Swiss Funding Agencies (Switzerland); NSTC (Taiwan); MHESI (Thailand); TUBITAK and TENMAK (T\"{u}rkiye); NASU (Ukraine); STFC (United Kingdom); DOE and NSF (USA).

\begin{sloppypar}
\setlength\emergencystretch{\hsize}
\hyphenation{Rachada-pisek} Individuals have received support from the Marie-Curie programme and the European Research Council and Horizon 2020 Grant, contract Nos.\ 675440, 724704, 752730, 758316, 765710, 824093, 101115353, 101002207, 101001205, and COST Action CA16108 (European Union); the Leventis Foundation; the Alfred P.\ Sloan Foundation; the Alexander von Humboldt Foundation; the Science Committee, project no. 22rl-037 (Armenia); the Fonds pour la Formation \`a la Recherche dans l'Industrie et dans l'Agriculture (FRIA) and Fonds voor Wetenschappelijk Onderzoek contract No. 1228724N (Belgium); the Beijing Municipal Science \& Technology Commission, No. Z191100007219010, the Fundamental Research Funds for the Central Universities, the Ministry of Science and Technology of China under Grant No. 2023YFA1605804, the Natural Science Foundation of China under Grant No. 12535004, and USTC Research Funds of the Double First-Class Initiative No.\ YD2030002017 (China); the Ministry of Education, Youth and Sports (MEYS) of the Czech Republic; the Shota Rustaveli National Science Foundation (Georgia); the Deutsche Forschungsgemeinschaft (DFG), among others, under Germany's Excellence Strategy -- EXC 2121 ``Quantum Universe" -- 390833306, and under project number 400140256 - GRK2497; the Hellenic Foundation for Research and Innovation (HFRI), Project Number 2288 (Greece); the Hungarian Academy of Sciences, the New National Excellence Program - \'UNKP, the NKFIH research grants K 131991, K 138136, K 143460, K 143477, K 147557, K 146913, K 146914, K 147048, TKP2021-NKTA-64, 2026-4.1.1-MISSZI\'{O}K-2026-00005 and 2025-1.1.5-NEMZ\_KI-2025-00004, and MATE KKP and KKPCs Research Excellence and Flagship Research Groups grants (Hungary); the Council of Science and Industrial Research, India; ICSC -- National Research Center for High Performance Computing, Big Data and Quantum Computing, FAIR -- Future Artificial Intelligence Research, funded by the NextGenerationEU program, and the Italian Ministry of University and Research (MUR) under Bando PRIN 2022 -- CUP I53C24002390006, PRIN PRIMULA 2022RBYK7T, and the ``Dipartimento di Eccellenza" program (2023-2027) at the Department of Physics of the University of Pisa (CUP I57G22000720004) (Italy); the Ministry of Science and Higher Education, project no. 2022/WK/14, and the National Science Center, contracts Opus 2021/41/B/ST2/01369, 2021/43/B/ST2/01552, 2023/49/B/ST2/03273, and the NAWA contract BPN/PPO/2021/1/00011 (Poland); the Funda\c{c}\~ao para a Ci\^encia e a Tecnologia (Portugal); the National Priorities Research Program by Qatar National Research Fund;  MICIU/AEI/10.13039/501100011033, ERDF/EU, ``European Union NextGenerationEU/PRTR'', grants ``Excelencia Mar\'{\i}a de Maeztu'' CEX2025-001620-M and CEX2023-001318-M, projects PID2022-142604OB-C21, PID2022-139519OB-C21, PID2023-147706NB-I00, PID2023-148896NB-I00, PID2023-146983NB-I00, PID2023-147115NB-I00, PID2023-148418NB-C41, PID2023-148418NB-C42, PID2023-148418NB-C43, PID2023-148418NB-C44, PID2024-158190NB-C22, PID2025-175065OB-C21, PID2025-168758OB-I00, PCI2024-155040-2, PCI2024-155032-2, PCI2024-155030-2, PCI2024-155090-2, PCI2024-155026-2, RYC2021-033305-I, RYC2024-048719-I, RYC2024-048318-I, CNS2023-144781, CNS2024-154769, Comunidad de Madrid (grants 2023-T1/COM-29356 and 2022-T1/IND-23859), Plan de Ciencia, Tecnolog\'{\i}a e Innovaci\'on de Asturias, and Xunta de Galicia (CIGUS Network of Research Centers project ED431B 2026/17), Spain; the Chulalongkorn Academic into Its 2nd Century Project Advancement Project, the National Science, Research and Innovation Fund program IND\_FF\_68\_369\_2300\_097, and the Program Management Unit for Human Resources \& Institutional Development, Research and Innovation, grant B39G680009 (Thailand); the Eric \& Wendy Schmidt Fund for Strategic Innovation through the CERN Next Generation Triggers project under grant agreement number SIF-2023-004; the Kavli Foundation; the Nvidia Corporation; the SuperMicro Corporation; the Welch Foundation, contract C-1845; and the Weston Havens Foundation (USA).
\end{sloppypar}
\end{acknowledgments}\section*{Data availability} Release and preservation of data used by the CMS Collaboration as the basis for publications is guided by the  \href{https://doi.org/10.7483/OPENDATA.CMS.1BNU.8V1W}{CMS data preservation, re-use and open access policy}.
\bibliography{auto_generated} 
\cleardoublepage \appendix\section{The CMS Collaboration \label{app:collab}}\begin{sloppypar}\hyphenpenalty=5000\widowpenalty=500\clubpenalty=5000\cmsinstitute{Yerevan Physics Institute, Yerevan, Armenia}
{\tolerance=6000
A.~Gevorgyan\cmsorcid{0000-0003-2751-9489}, A.~Hayrapetyan, V.~Makarenko\cmsorcid{0000-0002-8406-8605}, A.~Tumasyan\cmsAuthorMark{1}\cmsorcid{0009-0000-0684-6742}
\par}
\cmsinstitute{Marietta Blau Institute for Particle Physics, Vienna, Austria}
{\tolerance=6000
W.~Adam\cmsorcid{0000-0001-9099-4341}, L.~Benato\cmsorcid{0000-0001-5135-7489}, T.~Bergauer\cmsorcid{0000-0002-5786-0293}, M.~Dragicevic\cmsorcid{0000-0003-1967-6783}, S.~Gundacker\cmsorcid{0000-0003-2087-3266}, A.K.~Guven\cmsorcid{0009-0004-5670-5138}, M.~Jeitler\cmsAuthorMark{2}\cmsorcid{0000-0002-5141-9560}, N.~Krammer\cmsorcid{0000-0002-0548-0985}, A.~Li\cmsorcid{0000-0002-4547-116X}, D.~Liko\cmsorcid{0000-0002-3380-473X}, M.~Matthewman, A.~Pfeiffer\cmsorcid{0000-0001-5328-448X}, J.~Schieck\cmsAuthorMark{2}\cmsorcid{0000-0002-1058-8093}, R.~Sch\"{o}fbeck\cmsAuthorMark{2}\cmsorcid{0000-0002-2332-8784}, M.~Shooshtari\cmsorcid{0009-0004-8882-4887}, N.~Van~Den~Bossche\cmsorcid{0000-0003-2973-4991}, W.~Waltenberger\cmsorcid{0000-0002-6215-7228}, C.E.~Wulz\cmsAuthorMark{2}\cmsorcid{0000-0001-9226-5812}
% ...
\par}
$^{1}$Also at Yerevan State University, Yerevan, Armenia\\
$^{2}$Also at Technische Universit\"{a}t Wien, Vienna, Austria\\
% ...
\end{sloppypar}
\end{document}